\documentclass[11pt]{article}
\usepackage[letterpaper,margin=.86in]{geometry}
\usepackage{amsmath,amssymb,array,graphicx,booktabs,longtable,microtype}
\usepackage{pdflscape}
\usepackage[hidelinks]{hyperref}
\newif\ifreviewlines
\reviewlinesfalse
\ifreviewlines
  \usepackage[mathlines]{lineno}
\fi
\hypersetup{pdftitle={Placental divergences near the KT boundary}}
\newcommand{\Ttwo}{\ensuremath{T_2}}
\newcommand{\KT}{KT}
\title{Placental Superorders created by the Gates of Hell to Walk into the Valleys of Eden:\\[3pt]
\large Integrating body mass, evolutionary rates and ancestral polymorphism into Bayesian divergence time estimation reveals a rapid radiation of placental superorders near the KT/K--Pg boundary}
\author{Peter J.\ Waddell$^{1}$ and Hirohisa Kishino$^{2,3}$\\[4pt]
\small $^{1}$School of Agriculture and Environment, College of Sciences, Massey University\\
\small Private Bag 11 222, Palmerston North 4442, New Zealand\\
\small $^{2}$Graduate School of Agricultural and Life Sciences, The University of Tokyo, Tokyo, Japan\\
\small $^{3}$Research and Development Initiative, Chuo University, Tokyo, Japan}
\date{December 30, 2026.}
\begin{document}
\maketitle
\ifreviewlines\linenumbers\fi

\begin{abstract}
\setlength{\parskip}{0pt}
\setlength{\parindent}{1.5em}
\indent After a revolution in understanding, both the broad outlines and the specifics of placental ordinal and superordinal relationships have changed remarkably little since 1999. Many recent molecular analyses continue to place the root of Placentalia near 100 million years ago, despite striking disagreements among fossil calibrations and the record as a whole. These include not a single verifiable placental fossil from the Cretaceous. Genome-wide alignments do now offer an opportunity to select sites that may more closely approximate the assumptions of neutral models of substitution and coalescence.

In Bayesian divergence time estimation, a prior on evolutionary rate variability, itself governed by a hyperprior, helps decompose molecular branch lengths into evolutionary rates and time durations. This prior acts as an anchor towards a molecular clock of rate constancy. Its influence may be relatively modest downstream of well-constrained fossil calibrations, where dating is analogous to interpolation, but considerably stronger upstream, where dating involves extrapolation. Rates on these deeper branches may consequently be drawn towards the average rates of more recent branches. We found that estimated log evolutionary rates on 18 terminal branches downstream of fossil calibrations were negatively correlated with log body mass (median $r = -0.722$, 95\% credible interval $-0.897$ to $-0.424$), increasing in magnitude after incorporating additional cetacean divergence-time information ($r = -0.960$, $-0.977$ to $-0.936$). We used body mass to predict evolutionary rates on deeper branches, first by reanalysing posterior samples from BEAST2 and then by Hamiltonian Monte Carlo analyses. These latter analyses used a standard maximum likelihood tree before and after adjustments to edge lengths for ancestral polymorphism. The corresponding median correlations were $-0.944$ ($-0.966$ to $-0.900$) and $-0.946$ ($-0.966$ to $-0.905$), respectively. Both analyses placed the placental root close to 80 Ma and suggested a burst of most placental superordinal divergences around the KT boundary, irrespective of their inferred continental origins.

In our favored final analysis, we find 12 superorders, two orders and one deep intra-ordinal divergence with median times within 3 Myr of the Cretaceous--Palaeogene (K--Pg) boundary. If these dates are correct, vicariance due to continental breakup cannot explain the deepest placental divergences. Dispersal, including bouts of rapid dispersal potentially shared with other species, deserves closer attention, both around the boundary and during the preceding 15 Myr. From 80 Ma to 60 Ma the world is being revealed as a dynamic place. Giant southern sauropods suddenly reappear in the North American fossil record, northern duck-billed dinosaurs appear in Africa, and sauropod relationships suggest interchange between Europe and Africa. Ancestral placentals may well have followed similar routes before and shortly after the KT boundary mass extinction.
\end{abstract}

\section{Introduction}
\label{sec:introduction}
Our understanding of the phylogeny of placental mammals changed dramatically in 1999 with the publication of the results of a symposium held in Hayama, Japan. The cover figure accompanying Waddell et al. \cite{waddell1999hayama} presented, for the first time, a nearly wholly correct phylogeny of placental mammals at the ordinal and superordinal levels. Subsequent analyses, including those of Waddell et al. \cite{waddell2001} and Murphy et al. \cite{murphy2001}, and most large genomic alignments analysed since, have largely corroborated that tree. Indeed, many of the relationships that proved most difficult to resolve in 1999 and 2001 remain poorly resolved today.

More than just the clades but their divergence times estimated by Waddell et al. \cite{waddell1999dating} have also been corroborated in subsequent analyses of long alignments \cite{murphy2001,foley2023}. However, using some of the longest alignments then available, Waddell et al. \cite{waddell2001} pointed out major contradictions amongst the four best deep fossil calibrations available for placental mammals. The tarsier--human and rabbit--pika calibrations implied ages of crown Placentalia of 80 and 82 Ma, respectively, whereas the horse--rhinoceros calibration implied an age of 115 Ma and the Whippomorpha (whale--hippopotamus) calibration an extraordinary 143 Ma.

Waddell et al. \cite{waddell1999dating} used the opening of the South Atlantic at 100 Ma to recalibrate the divergence of Afrotheria and Xenarthra, close to the root of Placentalia. The names of many of the deepest clades in the tree, including Afrotheria, Atlantogenata and Laurasiatheria, reflect the geography of a period of continental fragmentation. Indeed, vicariance associated with the opening of the South Atlantic could explain the divergence of the two constituent lineages of Atlantogenata \cite{waddell1999dating}. Subsequent work  also suggested considerable sensitivity to the precise model used to extrapolate divergence times \cite{kitazoe2007,waddellkalakota2007,waddell2008fossils}. Such extrapolations could remain remarkably sensitive to fossil calibrations of much more recent nodes in the tree.

Highly conserved genomic events considered to have low probabilities of parallelism or convergence, such as larger indels \cite{waddellism1022} and some transposable element insertions \cite{murphy2007root}, support Atlantogenata. Later retroposon screens recovered insertions supporting all three rootings \cite{churakov2009,nishihara2009}. Together with the nucleotide-based edge lengths, these conflicting insertions suggest that the three-way divergence at the placental root was nearly simultaneous.

The data themselves have changed. Whereas Waddell et al. \cite{waddell2001} analysed sequences of protein-coding genes, Foley et al. \cite{foley2023} sampled individual nucleotide sites across the genome, spacing them at least 1 kb apart. Their sampling scheme was designed to distinguish sites evolving at different rates relative to neutral expectations, using phyloP scores to select nearly neutral, accelerated and conserved sites. Such schemes may help, but they need to be considered carefully from the viewpoint of ascertainment bias.

As yet no unequivocal fossil of a crown placental mammal has been discovered in Cretaceous deposits \cite{davies2017}. Thus, molecular divergence times placing the root of Placentalia at around 100 Ma, with many crown orders originating before the KT boundary, are in striking disagreement with the fossil record. Having said that, morphological analyses have a particularly poor track record in this realm. Most have been unable to place convergent taxa, such as the various anteaters or ungulates, with any reliability, and molecular data have contradicted nearly all of the deeper relationships inferred from morphology \cite{beck2018}. Nevertheless, there remains an enormous chasm between the molecular dates and what palaeontologists see in the fossil record. The radiation apparent in the first million years after the KT boundary seems to spring almost directly from the boundary itself. In one extreme scenario implied by the reconstruction of O'Leary et al. \cite{oleary2013}, only a single lineage ancestral to living placentals survived the KT boundary. Yet, the rapid diversification of mammals evident in the fossil record immediately after the boundary, consistent with ecological release following the extinction of nearly all large terrestrial vertebrates, is increasingly well attested to \cite{wilson2013,lyson2019}.

The fossil calibration points used are applied as prior distributions that then anchor the rest of the molecular dating in time \cite{waddellpenny1996} and ideally are considered alongside other major sources of uncertainty such as coalescent durations \cite{waddell1995,waddellpenny1996}, changes in molecular rate \cite{sanderson1997,thorne1998} and the uncertainty in the estimated tree \cite{felsenstein1985,pennyhendy1986} and its edge lengths \cite{waddell1995,waddellpenny1996}. These can be integrated together as discrete components in simpler scenarios \cite{waddellpenny1996}, but Bayesian frameworks offer a seamless way to put them together \cite{drummond2006relaxed,flouri2022relaxed}. The coalescent process is a convenient way to understand the effect of genetic diversity in genealogies and was initially applied using infinite-sites approximations. A first integration of them with a finite-sites model was a Hudson \cite{hudson1992}--Waddell \cite{waddell1995} estimator working with expected edge lengths corrected for multiple hits using Hadamard conjugations or integration of expected site patterns via the expected edge lengths of all genealogies (a rooted triple analysis).

The methods used to extrapolate divergence times from fossil calibrations have evolved considerably. Hasegawa and colleagues made extensive use of maximum likelihood, distinguishing, for example, between classes of mitochondrial sites evolving at different rates \cite{hasegawa1985}. One way of allowing for differences among sites was to assign a proportion of them a substitution rate of zero. Another was to allow rates to follow a gamma distribution. Fitting of gamma-distributed rates by maximum likelihood along with modelling multiple sources of error, was and is essential \cite{waddellpenny1996,steel1993,yang1993,yang1994}. The general time-reversible model \cite{tavare1986,waddellsteel1997} is now mature and ubiquitous, and it is increasingly important to ask whether it is doing well enough in a given situation.

At much the same time, the coalescent was being incorporated to assess uncertainty in species divergence times due to ancestral polymorphism \cite{waddellpenny1996,waddell1995}. It also provided a means of correcting estimated species-tree edge lengths for the time that lineages spent in ancestral populations before coalescing \cite{waddell1995}. Estimating internode durations in coalescent units then made it possible, given an estimate of the duration in generations, to ask how large the effective population ancestral to humans and chimpanzees had been \cite{waddell1995}. 

A further difficulty was how to extrapolate rates of molecular evolution from one lineage to another. Early analyses imposed a molecular clock \cite{hasegawa1985,hasegawa1987}. Another approach was to select paths to the root that appeared to have evolved at reasonably similar rates, avoiding unusually fast, slow or abnormal lineages \cite{waddell1999dating}. Sanderson \cite{sanderson1997} relaxed the clock by minimising squared differences in rate between ancestral and descendant edges, approximating a random walk. Thorne, Kishino and Painter \cite{thorne1998} modelled changes in the logarithm of the rate as a diffusion process, with the variance of the change increasing with elapsed time.

In parallel, considerable interest centred on one aspect of life history in particular, generation time \cite{ohta1993,bromham2011}. One explanation for the generation-time effect assumes that most mutations that eventually become substitutions arise from errors in copying DNA during germ-line cell divisions. Under this hypothesis, the relevant quantity is the number of germ-line cell divisions per year, which depends both on generation time and on the number of such divisions per generation \cite{bromham2011}. 

How to put more of this growing understanding together? Seo et al. showed how attributes on edges could be linked on a tree\cite{seo2004}, which was then used to model the joint evolution of substitution rates and continuous phenotypic characters \cite{poujol}. This approach has been applied to placental mammals, using life-history data to help estimate molecular rates and divergence times, but without an obviously substantial revelation of deep placental divergence times, even when body mass and longevity are considered \cite{lartillotdelsuc2012,phillipsfruciano2018}.

Our intention here is to bring together many of these methods and assumptions, along with a serious look at the best of the data and methods, to see whether a new synthesis might bridge the gap between molecules and fossils. One sign of progress would be to find that some of the deepest superordinal and ordinal divergences of living placental mammals occurred close to the KT boundary. 

\section{Terminology and notation}
\label{sec:terminology}
\begin{figure}[!ht]
\centering
\includegraphics[width=\linewidth,height=0.73\textheight,keepaspectratio]{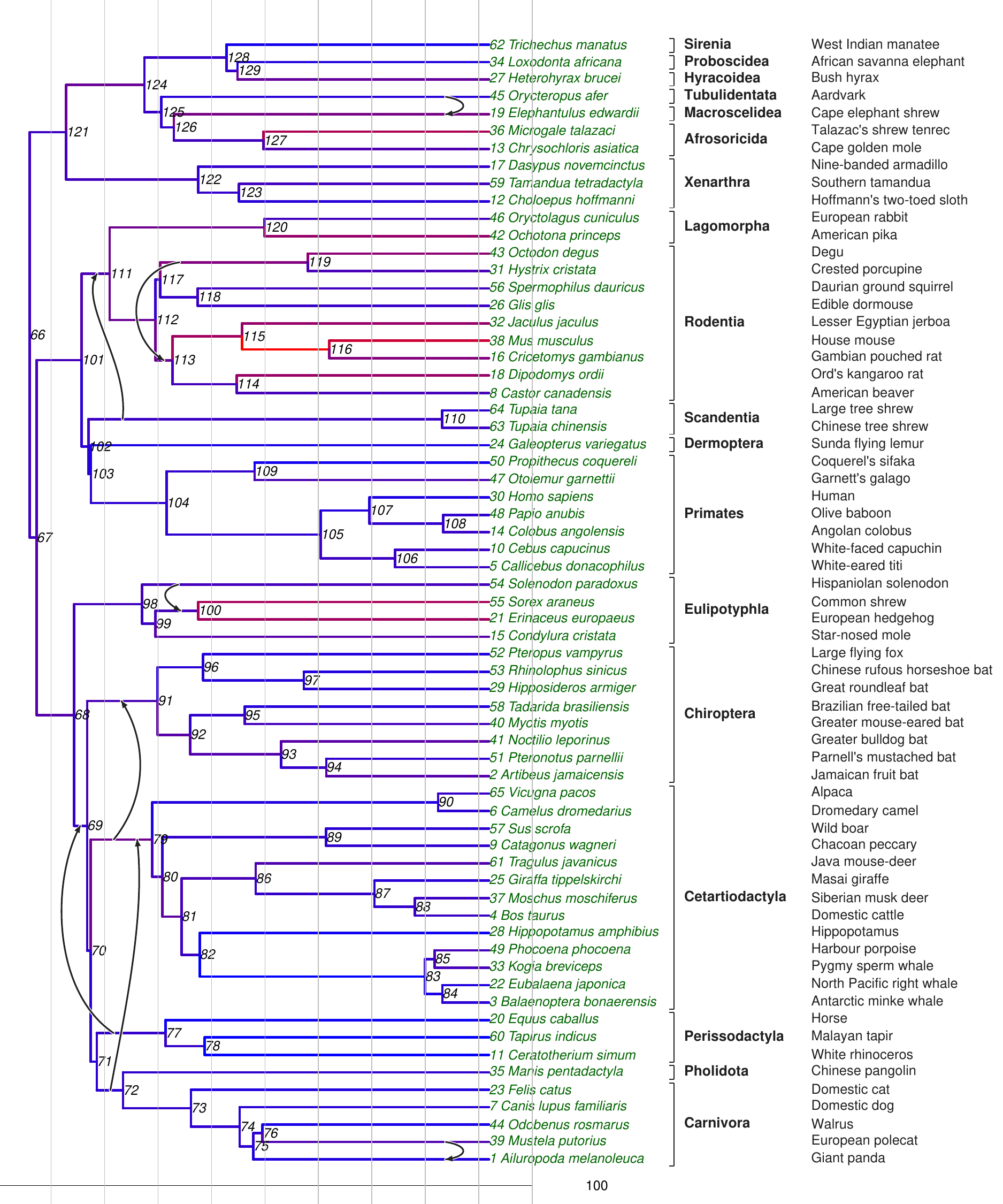}
\caption{\textbf{The numbered reference tree from the Beast2 analysis.} The root resolution was constrained. The short edge subtending Atlantogenata was estimated. The root of $T_2$ was treated as a trichotomy.}
\label{fig:beast-ape}
\end{figure}

\begin{description}
\item[\texttt{human\_ref65neutral}.] The original human-referenced alignment of 65 placental taxa designated neutral by the middle phyloP quintile scores as prepared by Foley et al. (2023)~\cite{foley2023}. Here we retain the 38,565 variable sites scored unambiguously in all 65 taxa.
\item[\texttt{human\_ref65pooled}.] The 121,594 complete variable sites comprise 38,565 neutral, 38,437 accelerated (first phyloP quintile) and 44,592 conserved (last quintile) sites.
\item[Complete site patterns.] Variable nucleotide sites scored unambiguously in all 65 taxa.
\item[Beast2 tree.] The standard Beast2 tree is shown in Figure~\ref{fig:beast-ape}. Each edge has the index of its descendant node.
\item[$T_2$.] The ML tree and edge lengths for the GTR+$\Gamma_4$ model with ascertainment correction of the \texttt{human\_ref65neutral} data, run in PAUP* and checked with IQ-TREE.
\item[$T_2^P$.] As above but using the pooled data, the unweighted trees are identical and their edge lengths are very similar.
\item[$e_1,e_2,e_3$.] Edge lengths associated with the three possible local quartet resolutions about each internal edge of T2, with $e_1$ denoting the nominated species-tree split, here the ML tree's resolution. $e_0$ denotes the star-tree configuration ($e_1=e_2=e_3=0$).
\item[2p.] A local coalescent-motivated model in which $e_2=e_3$ is expected and constrained.
\item[3p.] A model in which $e_1$, $e_2$ and $e_3$ are estimated without the equality constraint.
\item[2pj.] The joint 2p estimator. It estimates the local 2p quantities across the reference tree in one fit, where $e_1$ is nominated beforehand. All parameters of this model are optimized simultaneously. In 3pj the constraint $e_2=e_3$ is removed.
\item[$T_2(\mathrm{2pj})$.] The 2pj estimator applied to the 65neutral data with $e_1$ splits matching T2. Its internal edge lengths are $U=\max\{0,e_1-(e_2+e_3)/2\}$. See Appendix~\ref{app:example} for a numerical example.
\item[$F'_{11}, F'_{15}, F'_{\mathrm{ACGT}}$.] Fit of reconstructed and expected nucleotide frequencies on an ordinary ML edge. They use, respectively, the relative frequencies of the twelve off-diagonal cells, all sixteen cells, and the four nucleotide frequencies at the child. Test described in Waddell, Ota and Penny (2009). See Appendix~\ref{app:model-adequacy}.
\item[Hudson--Waddell rooted triples] A rooted-triple estimator of coalescent units (CU) and other associated parameters. Hudson~\cite{hudson1992} develops the initial approach through expected edge lengths of genealogies, and Waddell~\cite{waddell1995} adapts it to finite-sites models allowing multiple hits at sites, and uses it to estimate the coalescent fractions and coalescent corrected divergence times, effective population size of ancestors and to assess ancestral recombination. This rooted-triple formulation assumes that one lineage from each of the three groups enters the local process. The fourth group serves as the outgroup. When forming the split summary, AAGG and GGAA are assigned to the same split. This use of folded site patterns relaxes the need for the ingroup lineages to reach the outgroup node after coalescing completely (Appendix~\ref{app:hw-folded-patterns}).
\item[CU.] Coalescent units for a constant-sized diploid autosomal population, $c=t_{\mathrm{gen}}/(2N_e)$.
\item[Units.] Coalescent units (CU), substitution units (expected substitutions per site), and estimated real time (ages in Millions of years ago, Ma, and durations in millions of years, Myr).
\end{description}

\section{Materials and Methods}
\subsection{Sequence data and reference topology}
The sequence data analysed here are the 38,565 complete variable site patterns in \texttt{human\_ref65neutral}, from 65 placental species and the middle phyloP quintile. The phyloP scores themselves are based on larger 241-taxon alignments~\cite{foley2023}. The high-scoring and low-scoring panels were labelled conserved and accelerated, respectively. Their complete-variable subsets contain 44,592 and 38,437 sites, respectively. Together with the neutral sites these give 121,594 complete variable sites in the pooled alignment. Other filters applied were good-quality alignment of orthologous blocks, no more than six taxa with missing or gapped calls at the site and each subsequent single nucleotide character being at least 1~kb apart to reduce linkage. 

We used a general time-reversible nucleotide substitution model~\cite{tavare1986}. Among-site substitution rates were modelled with a gamma distribution~\cite{steel1993,yang1993,yang1994,waddellsteel1997}. We calculated the likelihood of each observed site pattern with Felsenstein's pruning algorithm, summing over possible ancestral states at the internal nodes~\cite{felsenstein1981}. 

We were seeing a larger difference in the analysis of sites with all taxa scored versus sites with missing data than between the phyloP ascertainment along with other odd properties such as the "conserved" selection evolving on average faster than the neutral fraction. This was eventually reconciled as a probable bug in the code used by Foley et al. to create the alignment. That is, if the phyloP score of the $i$th site met the filters and was in the appropriate quintile, then the site pattern of the $(i-1)$th site was put into the alignment. Ironically this error may result in a more robust analysis since ascertainment of a site pattern by its own phyloP score creates ascertainment biases that are difficult to untangle.  For 46,473 independently mapped chromosome X sites, all 46,473 matched their designated phyloP class when the score one nucleotide beyond the aligned site was used, compared with 4,392 when the score at the aligned site was used. An independent check of 6,716 sites in the first 20 Mb of chromosome 1 gave the same complete agreement after shifting the index by one (Appendix~\ref{app:snp}).

The Beast2 analyses were configured in BEAUti~\cite{beasttwo,bouckaert2019}. The site model is described in Section~\ref{sec:beast-baseline} and the fossil calibration priors in Section~\ref{methods:fossil-priors}. We added constant-site pattern weights in the Beast2 analysis and estimated an invariant-site component. For the variable sites we evaluated ML trees using PAUP*~\cite{swofford2002} and checked them with IQ-TREE~\cite{iqtree}, conditioning the likelihood on variability~\cite{lewis2001}.

Subsequent calculations implementing many of the algorithms described above were undertaken with the assistance of GPT-5 and GPT-6 models in ChatGPT~\cite{openai2025gpt5,openai2026gpt6}, principally through the generation and execution of Python code (see Appendix).

\subsection{Body-mass and longevity data}
Appendix~\ref{app:mass-evidence} gives the node index matching T2, with estimates of average body mass, and maximum longevity records. For extant taxa these are from the June 2025 AnAge mammal extract~\cite{tacutu2018}. Adult mass records were checked against the Amniote Life-History Database~\cite{myhrvold2015}. The appendix gives sources and possible alternative values for individual entries. Ancestral nodes were assigned an average mass where available, by fossil comparisons. Several deep ancestral node body masses were set to 50~g, close to the mean for the eutherian lineages traced across the KT boundary by Wilson~\cite{wilson2013}. Table~\ref{tab:tip-mass-inputs} lists the individual assignments. AnAge provides the extant records for the mass--longevity regressions (Appendix~\ref{app:anage}).

\subsection{Fossil calibration priors}
\label{methods:fossil-priors}
\begin{table}[!htbp]
\centering\small
\caption{Fossil calibration priors in Ma for the BEAST analysis and the later neutral dating analyses. The last group lists earlier trials excluded from the comparisons here.}
\label{tab:fossil-calibration-priors}
\begin{tabular}{@{}p{.30\linewidth}rp{.54\linewidth}@{}}
\toprule Fossil calibrated node & Node index & Input age prior density \\
\midrule
\multicolumn{3}{@{}l}{\textit{Original five BEAST priors}} \\
Perissodactyla & 77 & Normal, mean 58.0, SD 1.5 \\
Ceratomorpha (rhinoceros--tapir) & 78 & Normal, mean 55.0, SD 1.5 \\
Whippomorpha (hippopotamus--whale) & 82 & $49.1+\operatorname{Lognormal}(1.35,0.724)$ \\
Rodentia & 112 & $60+\operatorname{Exponential}(\text{mean }1.5)$ \\
Lagomorpha (pika--rabbit) & 120 & $29+\operatorname{Lognormal}(2.6,0.335)$ \\
\midrule
\multicolumn{3}{@{}l}{\textit{Two priors added to the later seven-factor analysis}} \\
Chiroptera (early bat fossils~\cite{jones2021}) & 91 & $56+\operatorname{Exponential}(\text{mean }1.5)$ \\
Stem Proboscidea (elephant--hyrax) & 129 & Mixture of $56+\operatorname{Lognormal}(\log 3,0.56052677)$ (weight 0.8) and Normal, mean 63.5, SD 1.5, truncated below 56 (weight 0.2) \\
\midrule
\multicolumn{3}{@{}l}{\textit{Seven fossil priors with the Rodentia minimum reduced to 58 Ma}}\\
Rodentia & 112 & $58+\operatorname{Exponential}(\text{mean }1.5)$ \\
\midrule
\multicolumn{3}{@{}l}{\textit{Separate historical trials}} \\
Whippomorpha & 82 & Original density truncated below 52.4 \\
Rodentia & 112 & Hard floor of 56 with no exponential density, or the factor omitted \\
\bottomrule
\end{tabular}
\end{table}

Waddell et al.~\cite{waddell1999dating} and Waddell and Kalakota~\cite{waddellkalakota2007} used a 55 Ma horse--rhinoceros calibration with 1.5 Myr uncertainty. Waddell~\cite{waddell2008fossils} proposed the revised ages of 58 Ma for horse--rhinoceros and 55 Ma for rhinoceros--tapir, retaining the earlier variance after consultation with Chris Beard and Mary Dawson.

The Rodentia prior follows the shifted exponential proposed by Waddell~\cite{waddell2008fossils}, with offset 60 Ma and exponential mean 1.5 Myr, which was inspired by discussions with Chris Beard and Mary Dawson and checked in the past year.

The Whippomorpha density follows the fossil-age rationale of Waddell~\cite{waddell2008fossils}. Its BEAST parameters give a mode of 51.38 Ma and a central 95\% interval of 50.03--65.04 Ma. This prior was checked with Hans Thewissen then and in the past year.

The Lagomorpha density follows the rabbit--pika fossil-age rationale in Waddell et al.~\cite{waddell2001} and Waddell~\cite{waddell2008fossils}. The BEAST density has a median of 42.46 Ma and a central 95\% interval of 35.98--54.96 Ma.

The lognormal parameters refer to the natural-log mean and standard deviation before adding the offset. The standard Beast2 analysis had no direct fossil calibration on the placental root. The stem Proboscidea calibration applies to the divergence of Proboscidea from its sister lineage, here the split within Hyracoproboscidea (node~129, elephant--hyrax). If Sirenia were the sister lineage, the calibration would follow the elephant--sirenian divergence, conditional on the placement of \emph{Eritherium} on the proboscidean stem~\cite{gheerbrant2009}.

\section{Results}

% ===== BEGIN former source: beast_baseline.tex =====
\subsection{BEAST analysis of the complete neutral alignment}
\label{sec:beast-baseline}
\begin{itemize}
\item This is a pretty standard Beast2 analysis set up using BEAUti based on the 65neutral dataset. It used multi-epoch Yule tree priors from the BICEPS package~\cite{bouckaert2022}, and the node priors above. It also allowed reversible jumps to submodels of the GTR gamma plus invariant sites model.
\end{itemize}
\paragraph{Data and model.}
The baseline dating analysis used \texttt{human\_ref65neutral}, restricted to 38,565 variable nucleotide columns scored unambiguously in all 65 placental taxa~\cite{foley2023}. The analysis did not use a likelihood conditioned on variability. Instead, it added 100,000 constant columns as pattern weights with \texttt{FilteredAlignment}: 31,437 A, 26,722 C, 17,677 G and 24,164 T. The invariant-site parameter estimates the proportion of invariant sites in the model.

The model used estimated nucleotide frequencies, four discrete gamma categories, and an invariant-site component. The archived draws used two bModelTest exchangeability models~\cite{bmodeltest}: full GTR in 2,701 draws, and the model tying the two transition exchangeabilities in 1,661 draws. Gamma heterogeneity and the invariant component were active throughout. The relaxed clock drew edge rates from an uncorrelated lognormal model with an estimated mean and dispersion, implemented using the optimised relaxed clock (ORC)~\cite{douglas2021}. The BICEPS Yule Skyline tree prior used ten groups with linked prior means~\cite{bouckaert2022}. After initial runs we imposed monophyly constraints matching $T_2$. For the root, this Beast2 analysis required a resolution and we chose Atlantogenata and Boreotheria. The short edge subtending Atlantogenata in the Beast2 chains is consistent with a root close to a trichotomy.
\paragraph{Mixing and chain combination.}
Slow mixing, particularly of the mean relaxed-clock rate and time scale, was a problem. Discussions and follow-up trials with Remco Bouckaert and the BEAST group compared proposal weights and examined runs with the topology or estimates in substitution units held fixed. In a later no-sequence-likelihood experiment, a tenfold increase in ORC proposal weights changed the reported mean-clock-rate ESS from 32 to 41 in 100 million steps. No real solution to poor mixing was discovered, so multiple chains were run for weeks. 

Four independent chains, each with about 120 million further steps following earlier burn-in runs, were checked against each other then thinned with LogCombiner every 100,000 steps to give a final effective sample size of 1,557. The resulting 4,362 paired log and tree records are indexed in the combined files from 0 to 436,100,000. All parameters had ESS of ~200 or more. We used the R package ape~\cite{paradisschliep2019} to visualise the reference tree. 

\paragraph{The standard Beast2 reference tree.}
The tree shown is the ML tree for \texttt{human\_ref65neutral}. Clades that were ambiguous in preliminary analyses with BEAST were fixed to those appearing in the ML tree and the chains run long then thinned. As we see later, these areas of local ambiguity seem to be associated with nearly simultaneous splits with apparently considerable failure to coalesce between events. ML favored Hyracoproboscidea (taxa 27 and 34) over the two local alternatives, including Tethytheria (Proboscidea + Sirenia). ML favored Afroinsectivora (13, 19 and 36) over a strong challenge from Macroscelidea + Tubulidentata. At the root of Rodentia the squirrel clade (Sciuromorpha) grouped with Ctenohystrica~\cite{huchon2000cteno}, rather than Ctenohystrica with the mouse clade (Supramyomorpha~\cite{delia2019rodent}), but with no statistically valid evidence to break that tie. ML favored Euarchonta (Primates + Dermoptera + Scandentia) over Scandentia as sister to Glires or to Glires + Primatomorpha. It favored Eueulipotyphla (55, 21 and 15) over solenodon with shrew and hedgehog (54, 55 and 21). Zooamata (Carnivora + Pholidota + Perissodactyla) grouped with Cetartiodactyla to form Fereuungulata. Competing resolutions included Pegasoferae (Zooamata + Chiroptera) and rearrangements that often broke up Zooamata as well.

The chains sampled a placental root median age of 86.67 Ma, with a central 95\% interval of 77.90--98.45~Ma. The sampled crowns of Atlantogenata, Boreotheria and Euarchonta had medians of 79.51, 83.11 and 73.45~Ma, respectively. The median coefficient of variation of the realised edge rates was 0.496. Each sampled tree's paired edge durations and rates, not just the summary tree, were used for the regressions in section 4.3.

\clearpage
% ===== END former source: beast_baseline.tex =====

\begingroup\linespread{.95}\selectfont
\subsection{A Coincidence?}
A visual evaluation of the ML tree and its edge lengths after rooting with a basal trifurcation suggests a remarkable feature. The alignment relative to the root of the ancestors of many superorders and even a few of the extant orders is striking. In Waddell et al. 1999 a backbone method of dating clades was made where a calibration on a single "reliable" or "typical" lineage was extrapolated back to deep ancestral nodes. If particular taxa are considered more representative of the earliest ancestors, it is reasonable to consider what projection of a backbone rate back down to other deep nodes implies. Here we do this with a range of taxa that are often considered particularly like the as yet unsampled ancestral forms that existed in the Cretaceous. Within the clade Afroinsectiphilia there are three such living taxa in this data set that are a reasonable match to what the deepest Cretaceous ancestors were like in size, general form and ecology particularly diet. Their masses of ~43 g for the Cape golden mole, 50 g for the Cape elephant shrew and 50 g for Talazac's shrew tenrec are all close to the average size of the Eutherians that Wilson (2013) can trace with fossils over the KT boundary. Amongst them the elephant shrew shows the most unremarkable or average apparent rate since the origin of their shared superorder. 

Outside of these taxa, the other commonly identified living taxa that seem to best approximate assumed Cretaceous ancestors are Scandentia (tree shrews), and Eulipotyphla (the true Lipotyphla) comprised of shrews, hedgehogs, moles and solenodons. Tree shrews seem "primitive" in some ways, but advanced in others. Their diet is rather more enriched in fruits and plant material than is commonly assumed for Cretaceous ancestors, and like the rest of Euarchonta, show signs of derived arboreality and encephalization. In turn, later we will see all Euarchonta may have a distinctly increased longevity amongst placentals, making them a potentially problematic proxy for molecular work. Amongst the Eulipotyphla, shrews’ size and ecology make them a rather good match to assumed deep ancestors, and the hedgehog somewhat less so due mainly to their size. In diet, moles seem a good match. A subterranean lifestyle may reduce exposure to predators and contribute to increased longevity, although the effect of fossoriality on mammalian longevity remains disputed~\cite{healy2014,healy2015}. Solenodons keep the diet somewhat, although more omnivorous, they are also rather large and their rather unique island ecology/history with minimal direct competition, may have resulted in longer lifespans and reduced evolutionary rates long term. It is their recently extinct relatives in the genus \emph{Nesophontes} that appear a much better bet for a "living fossil" label, with their smaller size and much more insectivorous diet; unfortunately they are extinct but subfossil (including less than 1000 years) so there remains hope of a reasonable genomic sequence.

\subsubsection{A Single-lineage substitution rate}
Let $d(v)$ be the sum of lengths in substitutions per site from the displayed root $R$ to node $v$. We take Cape elephant shrew (\emph{Elephantulus edwardii}) at the present as the reference and assign sampled crown Afroinsectiphilia $A$ an age of $t_A=66.00$ Ma, or essentially at the estimated age of 66.05+/-0.05 for the KT boundary. For reference tip $s$,
\begin{equation}
r_s=[d(s)-d(A)]/t_A,\qquad
\widehat t_R=t_A+d(A)/r_s,\qquad
\widehat t_v=\widehat t_R-d(v)/r_s .
\label{eq:elephant-shrew-transfer}
\end{equation}
The calibration uses the average rate along the entire crown-to-tip path, not just the terminal edge. No fossil age is assigned to the root or anywhere else in the tree. In the figure we plot the \KT{} boundary at 66.05 Ma, close to the $^{40}$Ar/$^{39}$Ar estimate of 66.052 Ma~\cite{sprain2018}. What is of particular interest is the estimation of a wide range of other deep placental node ages.

\subsubsection{Projected ages}
Table~\ref{tab:main_ages} gives the projected ages of the deep placental divergences.

\subsubsection{Superorders coming out very close to the KT boundary}
On \Ttwo{}, many superorders including Laurasiatheria, Supraprimates, Euarchonta, Scrotifera, Primatomorpha, Fereuungulata, Afrotheria, Zooamata and Glires project to very close to the KT boundary. The projected crown ages of the orders Xenarthra and Eulipotyphla are 66.55 and 64.59 Ma, respectively. The corresponding estimates for the superordinal clades Ferae and Afroinsectivora are 65.69 and 65.19 Ma. Afroinsectiphilia is the 66.00 Ma calibration. Primates projects to 64.73 Ma. We consider 60--64 Ma more likely for Primates.

Many of the extant orders and superorders of placentals seem to stay pretty small until about the Early Eocene, say 50 Ma, so we consider in Table~\ref{tab:main_ages} how well the elephant shrew rate estimates their ages. Many of these ages seem remarkably realistic, including that of Cetartiodactyla, which can cause problematic molecular dating due to its relatively long ancestral stem and suborder edge lengths.

\par\endgroup
\newgeometry{margin=.53in}
\begin{landscape}
\begin{figure}[p]
\centering
\includegraphics[width=.98\linewidth,height=6.45in,keepaspectratio]{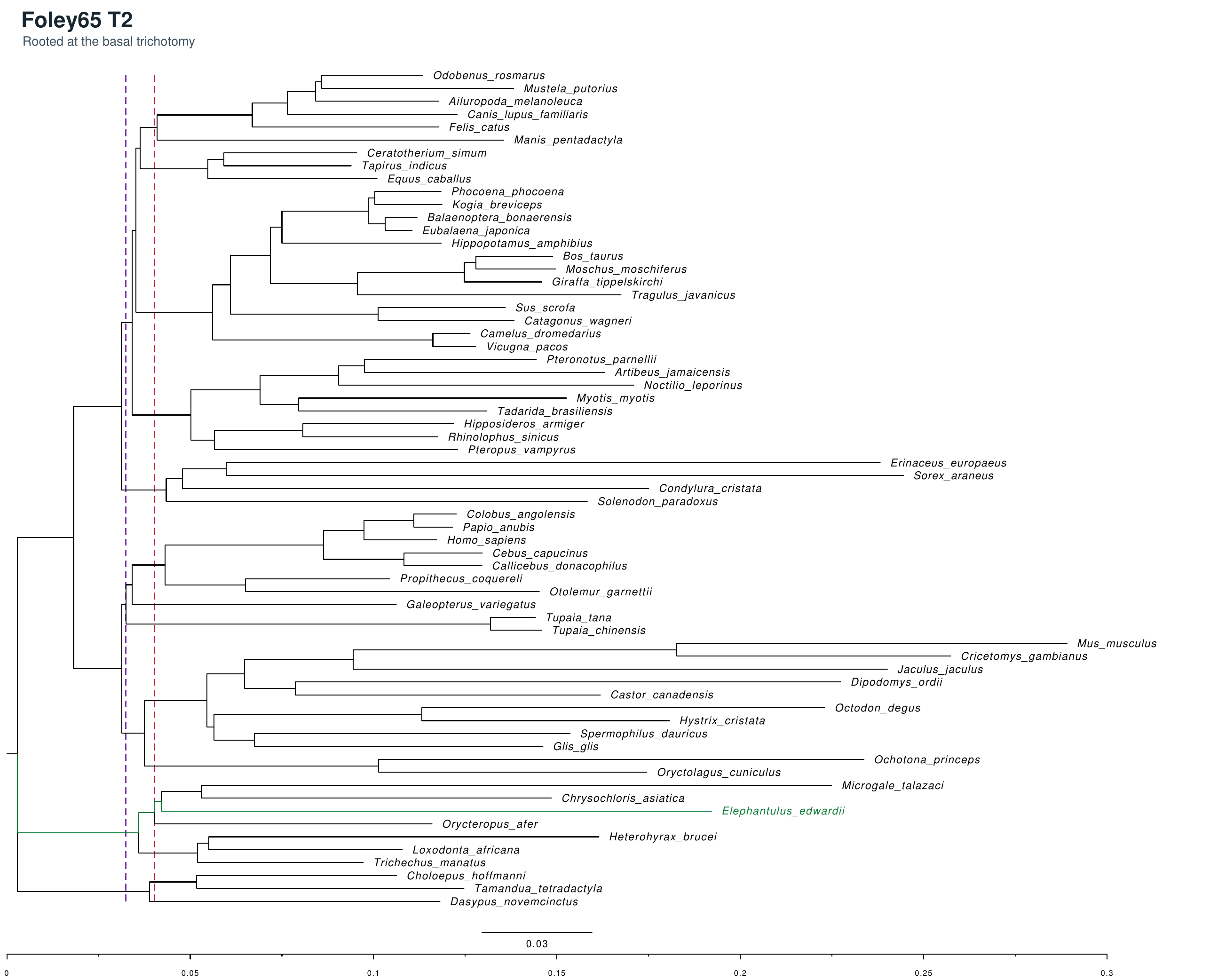}
\caption{\textbf{ML tree \Ttwo{} for the 65neutral dataset} The tree is rooted at the basal trichotomy. Edge lengths are in substitutions per site. Red dashes mark an equal distance from the root as crown Afroinsectiphilia in substitution units and purple dashes mark the same for crown Euarchonta. The path from the root to the Cape elephant shrew (\emph{Elephantulus edwardii}) and its tip label are in green. Appendix~\ref{app:proxies} gives corresponding projections for other living mammals assumed to retain substantial aspects of the ecology and lifestyle of Cretaceous placentals.}
\label{fig:raw-t2-full}
\end{figure}
\end{landscape}
\restoregeometry

\clearpage
% ===== BEGIN former source: tables/Table1_T2_Cape_Sengi_APE.tex =====
\begingroup\footnotesize
\renewcommand{\arraystretch}{.94}
\begin{longtable}{@{}r p{.57\linewidth} r@{}}
\caption{Cape elephant shrew projections on \Ttwo{}. The table gives projected ages that come out at 50 Ma (early Eocene) or older. Node IDs follow Figure 1.}\label{tab:main_ages}\\
\toprule Node index & Sampled clade/node & Age (Ma) \\
\midrule
\endfirsthead
\toprule Node index & Estimated clade/node & Age (Ma) \\
\midrule
\endhead
\bottomrule
\endfoot
66 & Placental root (\Ttwo{} display) & 82.22 \\
67 & Boreotheria & 75.56 \\
68 & Laurasiatheria & 69.90 \\
69 & Scrotifera & 68.63 \\
70 & Fereuungulata & 68.20 \\
71 & Zooamata & 67.67 \\
72 & Ferae & 65.69 \\
73 & Carnivora & 54.40 \\
74 & Caniformia & 50.24 \\
77 & Perissodactyla & 59.68 \\
78 & Ceratomorpha & 57.77 \\
79 & Cetartiodactyla & 59.11 \\
80 & Artiofabula & 56.99 \\
81 & Cetruminantia & 52.26 \\
82 & Whippomorpha & 50.89 \\
91 & Chiroptera & 61.68 \\
92 & Yangochiroptera & 53.48 \\
96 & Yinpterochiroptera & 58.88 \\
98 & Eulipotyphla & 64.59 \\
99 & Eueulipotyphla = Condylura + Erinaceus + Sorex & 62.65 \\
100 & Erinaceus + Sorex & 57.48 \\
101 & Supraprimates & 69.83 \\
102 & Euarchonta & 69.36 \\
103 & Primatomorpha & 68.62 \\
104 & Primates & 64.73 \\
109 & Strepsirrhini & 55.22 \\
111 & Glires & 67.19 \\
112 & Rodentia & 59.78 \\
113 & Castor + Cricetomys + Dipodomys + Jaculus + Mus & 55.33 \\
117 & Glis + Spermophilus + Ctenohystrica & 58.95 \\
118 & Glis + Spermophilus & 54.14 \\
122 & Xenarthra & 66.55 \\
123 & Pilosa & 61.00 \\
124 & Afrotheria & 67.85 \\
125 & Afroinsectiphilia & 66.00 \\
126 & Afroinsectivora & 65.19 \\
127 & Afrosoricida & 60.44 \\
128 & Paenungulata & 60.88 \\
129 & Hyracoproboscidea & 59.53 \\
\end{longtable}
\endgroup
% ===== END former source: tables/Table1_T2_Cape_Sengi_APE.tex =====

\subsection{Monsters}
As they like to say in international relations these days, I have seen the monsters and the monsters are US. What I guess they must mean by this is that compared to our forebearers, including our Cretaceous ancestors, we truly are monsters. With an historical average human weight of nearly \(5 \times 10^4\) g we are about a thousand times heavier than the eutherian mammals that Wilson (2013)~\cite{wilson2013} tracks over the KT boundary. And like the mice of Gough Island, it seems the average American, trailed closely by many other nationalities, are well on track to be over ten thousand times the weight of these Cretaceous/Tertiary survivors. Truly monstrous.

\subsubsection{Body-mass informed tip to root regressions}
\paragraph{Posterior sample for projection.}
The regressions use the 4,362 samples from Section~\ref{sec:beast-baseline}. These body mass informed projections neither refit the original Beast2 model nor change the five fossil calibration priors. The sampled ages of the reference nodes were retained in each draw. Ceratomorpha supplied a fossil calibration but was not used for a separate projection to the root. The body masses assigned to the terminal and internal nodes are given in Appendix~\ref{app:mass-evidence}.

\paragraph{Edge lengths and per-draw regression.}
We used the fixed body-mass inputs described in Materials and Methods and Appendix~\ref{app:mass-evidence}. Let $M_i$ and $M_{p(i)}$ be the masses at the child and parent of edge $i$. For each tree sampled $j$, we fit an unweighted OLS regression with intercept,
\[
 x_i=\tfrac12\{\log_{10} M_{p(i)}+\log_{10}M_i\},\qquad
 \log_{10}r_{ij}=\alpha_j+\beta_j x_i+\epsilon_{ij}.
\]
The training edges, numbered by their child nodes, were 11, 60, 20, 3, 22, 33, 49, 28, 8, 18, 16, 38, 26, 56, 31, 43, 42, and 46. For the diagnostic comparison in Appendix~\ref{app:hiro-regression-diagnostics}, one fit retained all 18 BEAST terminal rates. In the whale-rate fit, edges 49 and 33 used their draw-specific estimates in substitution units divided by 32.5~Myr, and edges 22 and 3 used lengths divided by 27~Myr. Each divisor was applied to its own column before fitting, avoiding vector recycling. The four replacements affect only the rate regression.

\paragraph{Upstream projection.}
For each edge, the revised duration $t'_{ij}$ was its sampled length $b_{ij}=r^{\mathrm{BEAST}}_{ij}t^{\mathrm{BEAST}}_{ij}$ divided by $10^{\alpha_j+\beta_jx_i}$. We kept the draw's original age at each reference node and added the revised durations in Myr from that node to the root:
\[
\begin{array}{l@{\quad}l@{\quad}l}
\text{Reference} & \text{Age from original time edges} & \text{Upstream revised edges} \\
77 & t_{20} & 77,71,70,69,68,67 \\
82 & t_{28} & 82,81,80,79,70,69,68,67 \\
112 & t_{43}+t_{119}+t_{117} & 112,111,101,67 \\
120 & t_{46} & 120,111,101,67 .
\end{array}
\]
The paths to the root share posterior tree draws and edges. Their quantiles do not propagate uncertainty in the ancestral mass estimates or in the four replacement rate divisors. This is a post-processing calculation, distinct from the related published dating model~\cite{kitazoe2007}.

\paragraph{Regressed root ages adjusting for body mass}
With the body masses given in Appendix~\ref{app:mass-evidence} and the whale rates recalculated using crown ages of 32.5 Ma for Odontoceti and 27 Ma for Mysticeti (for cetacean divergences see \cite{geisler,marx}), projections from Perissodactyla, Rodentia and Lagomorpha give median root ages of 71.74--75.92~Ma. The Whippomorpha projection gives 84.24~Ma (central 95\% of draws 79.74--90.06~Ma). The median regression slope was $-0.19167$ and the median in-sample $R^2$ was 0.92086 (Table~\ref{tab:hiro}).

\begin{table}[!htbp]
\centering\small
\caption{Root age projections using a body mass informed evolutionary rate regression. Ages in millions of years ago, Ma. Entries are medians with the 2.5th and 97.5th percentiles of the 4,362 draws in brackets. The reference ages were held unchanged, i.e. not resampled, tree draw by draw.}
\label{tab:hiro}
\begin{tabular}{@{}lrr@{}}
\toprule Reference & BEAST anchor age & Projected root age \\
\midrule
% ===== BEGIN former source: tables/hiro_ages.tex =====
Perissodactyla (77) & 57.97 [55.64--60.32] & 75.92 [72.33--80.28] \\
Whippomorpha (82) & 51.39 [49.77--55.18] & 84.24 [79.74--90.06] \\
Rodentia (112) & 62.13 [60.10--68.63] & 73.99 [70.05--82.14] \\
Lagomorpha (120) & 43.28 [36.68--52.94] & 71.74 [62.91--84.18] \\
% ===== END former source: tables/hiro_ages.tex =====
\relax% Preserve the original table alignment at the former input boundary.
\end{tabular}
\end{table}

\subsubsection{Life-history and molecular rate results}
\begin{figure}[!htbp]
\centering
\includegraphics[width=\linewidth]{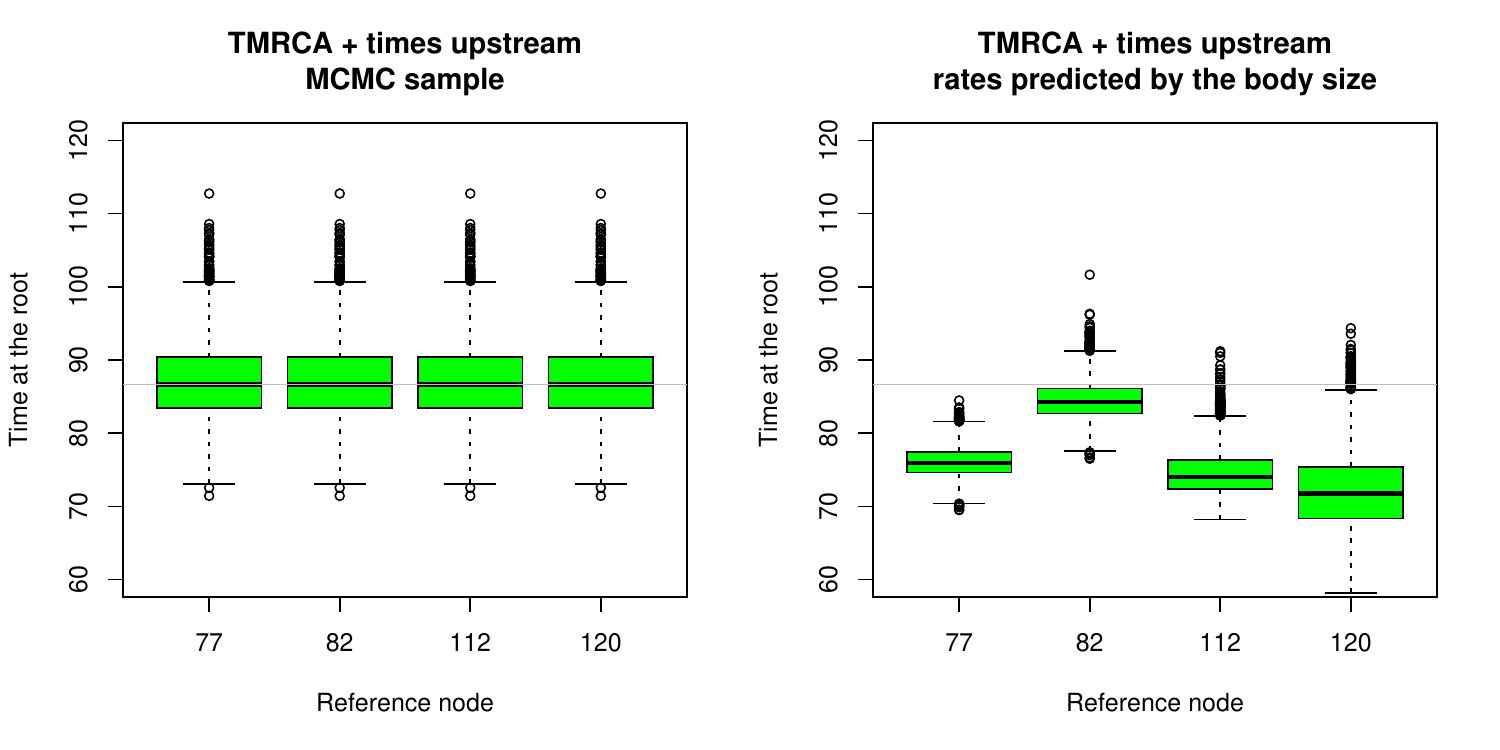}
\caption{\textbf{Root-age projections with the revised body-mass inputs.} The left panel gives the scatter of BEAST root ages. The right panel compares the four body mass informed root projection routes. Root ages are medians in Ma, with central 95\% intervals in brackets (2.5th and 97.5th percentiles of 4,362 draws). All four reference nodes give the same Beast2 root age in the left panel, 86.67 [77.90--98.45]. In the right panel the projected root ages are 75.92 [72.33--80.28] for Perissodactyla (77), 84.24 [79.74--90.06] for Whippomorpha (82), 73.99 [70.05--82.14] for Rodentia (112) and 71.74 [62.91--84.18] for Lagomorpha (120). Whiskers follow the 1.5 interquartile range rule.}
\label{fig:hiro-box}
\end{figure}

A human, rhinoceros, elephant, or whale is a poor guide to the size of a typical Late Cretaceous eutherian. At Corral Bluffs, early Paleocene increases in maximum mammalian body mass accompanied rapid changes in diversity and the appearance of new ecomorphs~\cite{lyson2019}. One of the best modern proxies is that house mice on Gough Island evolved exceptionally large body size and skeletal modifications in an environment where they were suddenly near top carnivores and they did this within a few hundred generations~\cite{gray2015gough}. Large body size matters to molecular dating if it covaries with slower reproduction and fewer substitutions per calendar year. Calibrating with a rate from a derived, slowly evolving lineage can then seriously overestimate the time required to accumulate substitutions on edges populated with much smaller ancestors. Mammalian comparisons support a role for life history, but the exact relationships vary with data and rate measure~\cite{welch2008,phillips2016,phillipsfruciano2018}. Later we give an example of our own regressions using the June 2025 AnAge extract to regress log maximum longevity against log adult body mass in living mammals (Appendix~\ref{app:anage}, Figure~\ref{fig:anage}). In the body mass informed regressions of Figure~\ref{fig:hiro-box}, the root age agrees very well for three of the fossil calibrations and is a bit older for the whale lineage. Overall the root ages are markedly younger than those predicted by a popular "typical" Bayesian dating analysis.

\subsection{Evaluating and correcting for the coalescent process}
In this section we explore some simple ways to assess evidence across $T_2$ and $T_2^P$ for incomplete coalescence on internal edges. We do this by jointly estimating the length in substitutions of $e_1$, the edge in the ML tree and assumed to be the species tree edge, and simultaneously the length of the two nearest neighbor interchange edges, $e_2$ and $e_3$. By working with these numbers it is possible to make a prediction of what the edge length in the species tree should be.
\subsubsection{Hudson--Waddell estimator and finite-site estimation}
\label{methods:hw}
The Hudson--Waddell estimator uses expected edge lengths of genealogies under the coalescent~\cite{hudson1992,hudson1983,pamilonei1988} and then finite-sites corrections using folded site patterns~\cite{waddell1995,waddell2011}. For the species-tree split $AB\mid CO$ from the rooted triple $((A,B),C)$ and outgroup $O$, let $e_1,e_2,e_3$ denote the edge estimates in substitution units for $AB\mid CO$, $AC\mid BO$, and $AO\mid BC$, respectively. Define
\begin{equation}
D=e_1-\tfrac12(e_2+e_3).
\label{eq:hwlength}
\end{equation}
The dominant $e_1$ signal identifies induced species tree signal in the isolated, single-lineage-per-arm Kingman model with equal mutation opportunity per coalescent unit (CU) and no migration. The two alternatives $e_2$ and $e_3$ estimate the exchangeable ancestral coalescent contribution. See Appendix~\ref{app:hw-folded-patterns} for the derivation and the scope of cancellation across the node where the outgroup joins the tree. Edge-length estimates associated with folded site patterns are not topology probabilities, and a negative value of $D$ should be treated as a diagnostic, not literally a negative species tree edge length.

Here we use Felsenstein's pruning algorithm to obtain the sitewise conditional likelihoods from the four subtrees meeting the two ends of the internal edge under consideration. Under a stationary reversible substitution model, the four conditional likelihood vectors include a rootward component. Edges surrounding the internal edge of interest use finite-state transition matrices. At the focal location let $Q$ be the normalized generator, $\gamma$ the gamma category, and $h=\sum_i e_i$. The local exact-transition mixture weights the three configurations by $e_i/h$ and uses central transition $\exp(\gamma hQ)$. The corresponding Euler/Taylor approximation uses $I+\gamma hQ$ at the centre. For nonnegative lengths, $h=0$ requires $e_1=e_2=e_3=0$. The weights are then undefined, but all three configurations give the same likelihood with the identity transition at the centre. Three equal positive lengths also give $U=0$, yet $h>0$. Under the coalescent with positive substitution rates we generally expect $h>0$, even after allowing for boundary effects and choosing the largest entry as $e_1$. A 2p fit constrains $e_2=e_3$, whereas 3p estimates them separately. Both reestimate the background lengths and substitution parameters. This mixture does not integrate over the full distribution of coalescent genealogies. Instead, it works with local expectations and, hopefully, the dominant terms.

\subsubsection{Joint 2p estimation}
On $T_2(\mathrm{2pj})$, the nominated resolution at each of the 62 internal edges is fixed. We jointly estimate two quantities per edge, $e_1$ and the common value $e_2=e_3$. Changing the reference tree can change the fit. Interchanges that share an endpoint cannot occur together in one configuration. A full joint fit reestimates the edge lengths and substitution parameters. Appendix~\ref{app:example} gives a worked example comparing the ordinary ML, local 2p and joint 2p estimates at internal edge 108.

\subsubsection{Do departures from the fitted model accompany unequal \texorpdfstring{$e_2$ and $e_3$}{$e_2$ and $e_3$}?}
It is very useful to have measures of fit that can isolate deviations from model expectations to an edge in the tree. Such a statistic herein called F' is described in Waddell, Ota and Penny (2009) and is implemented here in a range of forms.
We found no consistent positive association between these discrepancies and the absolute difference between $e_2$ and $e_3$. That is reassuring that the model might be robust but, generally in phylogenetics, more detailed analyses of model adequacy or not are a long-term lacuna. We use separate local 3p fits for this comparison because 2pj imposes equality. The rank correlation with $F'_{11}$ was $-0.350$ and fell in magnitude to $-0.116$ after accounting for the ordinary ML edge length (Appendix~\ref{app:imbalance}).

\subsubsection{Runs of site patterns supporting the three resolutions}
For each of the 62 internal edges we used the local Euler 2p fit to calculate the probability that a site pattern arose with a substitution on each of $e_1$, $e_2$ or $e_3$, considered separately. We counted adjacent pairs of sites supporting the same resolution at probability thresholds of 0.5 and 0.8. We also tested the maximum of the three probabilities, allowing the resolution to differ between sites. We retained the original column order and counted runs separately within each constituent alignment of Pooled65.

Conditional on the number of qualifying sites in each alignment, we used the exact distribution of runs under random ordering~\cite{mood1940}. For Pooled65 we convolved the three distributions of adjacent pair counts. None of the 496 one-sided tests per dataset remained significant at 0.05 after Holm adjustment~\cite{holm1979}. The smallest adjusted probabilities were 0.701 for Neutral65 and 0.111 for Pooled65. This checks clustering in alignment order and does not exclude genomic linkage.

In an exploratory test we summed the number of adjacent pairs supporting $e_1$ over all 62 internal edges. We permuted whole columns 9,999 times within each constituent alignment, using the same permutation for all edges. At the 0.5 threshold Neutral65 had 1,460 pairs against a permutation mean of 1,442.2 ($p=0.313$). Pooled65 had 5,007 against 4,744.0 ($p=0.0001$). Most of this excess came from the conserved sites, with 2,048 pairs against 1,866.9 ($p=0.0001$). At the 0.8 threshold the corresponding probabilities were 0.5343 for Neutral65 and 0.0014 for Pooled65. These one-sided permutation probabilities are unadjusted.

To assess the magnitude of this effect, we estimated the effective number of sites contributing to the frequencies of support for $e_1$. Allowing for autocorrelations extending over 50 successive sites, the estimated effective sample sizes were 94.2\% and 91.2\% of the actual numbers of neutral and conserved sites, respectively. For the 26 divergences considered in relation to the KT boundary, the corresponding estimate for Neutral65 was 97.6\%, declining to 95.8\% when correlations extending over 100 sites were included. For the likelihood scores associated with $e_1$, the corresponding effective sample sizes were 97.2\% and 97.4\% for Neutral65 and Pooled65, respectively. Appendix~\ref{app:siteess} gives full details of the methods used to estimate effective sample sizes for both support frequencies and likelihood scores. Further examination of runs is justified in the future, but currently they do not seem a substantial issue.

\subsection{Bayesian chains informed by body mass to better date nodes in the tree of placental mammals}
We next investigated the effect of incorporating body mass into Bayesian estimation of divergence times using the edge lengths of $T_2$ and $T_2(\mathrm{2pj})$ (Table~\ref{tab:bodydating}). The first analyses retained the five fossil calibration priors of the standard Beast2 analysis. We then added fossil priors for Chiroptera and stem Proboscidea and, finally, reduced the minimum age of Rodentia from 60 to 58 Ma. Within these Bayesian chains, we regressed log substitution rate on log body mass independently of longevity. We used the geometric mean of the two endpoint body masses on every edge.

With the original five fossil priors, the estimated median age of Placentalia decreased from 86.67 Ma in the standard Beast2 analysis to 81.16 Ma using $T_2$ and 78.08 Ma using $T_2(\mathrm{2pj})$. With seven fossil priors the estimates were 80.82 and 78.11 Ma, respectively. Reducing the minimum age of Rodentia to 58 Ma gave estimates of 80.26 and 77.53 Ma.

Across the six analyses the posterior median substitution rates at a given body mass were 0.663--0.669 times the background rate in Euarchonta and 0.510--0.537 times that rate in Chiroptera. At the same mass the separate AnAge regressions predict maximum longevities of $10^{0.331958}=2.15$ and $10^{0.422885}=2.65$ times the background value, respectively (Appendix~\ref{app:anage}). The larger increase in longevity and the larger reduction in substitution rate both occur in bats.

A particularly striking feature of these results is the compression of many of the deeper placental divergences towards the KT boundary. Of the 26 divergences considered, six had median estimates within 3 Myr of the boundary in the standard Beast2 analysis. The corresponding numbers using $T_2(\mathrm{2pj})$ were eight, thirteen and fifteen under the three successive sets of fossil priors. The model, fossil priors, computational methods and posterior diagnostics are described in Appendix~\ref{app:bayesmass}. Figure~\ref{fig:KT} compares 15 of these divergences across three analyses. For both Neutral65 and Pooled65, the 2pj median ages for the first 14 fall within 3~Myr of the boundary. The proportion of posterior draws in which all 14 ages jointly fall in that interval was 11.39\% for Neutral65 and 10.58\% for Pooled65.

\begin{table}[!htbp]
\centering\small
\caption{Bayesian body mass informed analyses and comparison trees. Root ages are in Ma. The last column counts divergences within 3 Myr of 66.05 Ma.}\label{tab:bodydating}
\begin{tabular}{@{}lrrr@{}}
\toprule
Analysis & Root age & 95\% credible interval & Within 3 Myr / 26\\
\midrule
Standard Beast2 & 86.67 & 77.90--98.45 & 6\\
Elephant shrew & 82.22 & --- & 12\\
\midrule
\multicolumn{4}{l}{\textbf{Bayesian body mass informed analyses with five fossil priors.}}\\
$T_2$ & 81.16 & 76.29--87.59 & 8\\
$T_2(\mathrm{2pj})$ & 78.08 & 73.82--83.82 & 8\\
\midrule
\multicolumn{4}{l}{\textbf{Adding in Chiroptera and Proboscidea fossil priors.}}\\
$T_2$ & 80.82 & 76.62--86.13 & 8\\
$T_2(\mathrm{2pj})$ & 78.11 & 74.38--82.86 & 13\\
\midrule
\multicolumn{4}{l}{\textbf{Now only dropping Rodentia minimum from 60 to 58.}}\\
$T_2$ & 80.26 & 75.88--85.67 & 9\\
$T_2(\mathrm{2pj})$ & 77.53 & 73.62--82.43 & 15\\
\bottomrule
\end{tabular}
\end{table}
\clearpage
\begin{figure}[!htbp]
\centering
\includegraphics[width=\linewidth,height=.80\textheight,keepaspectratio]{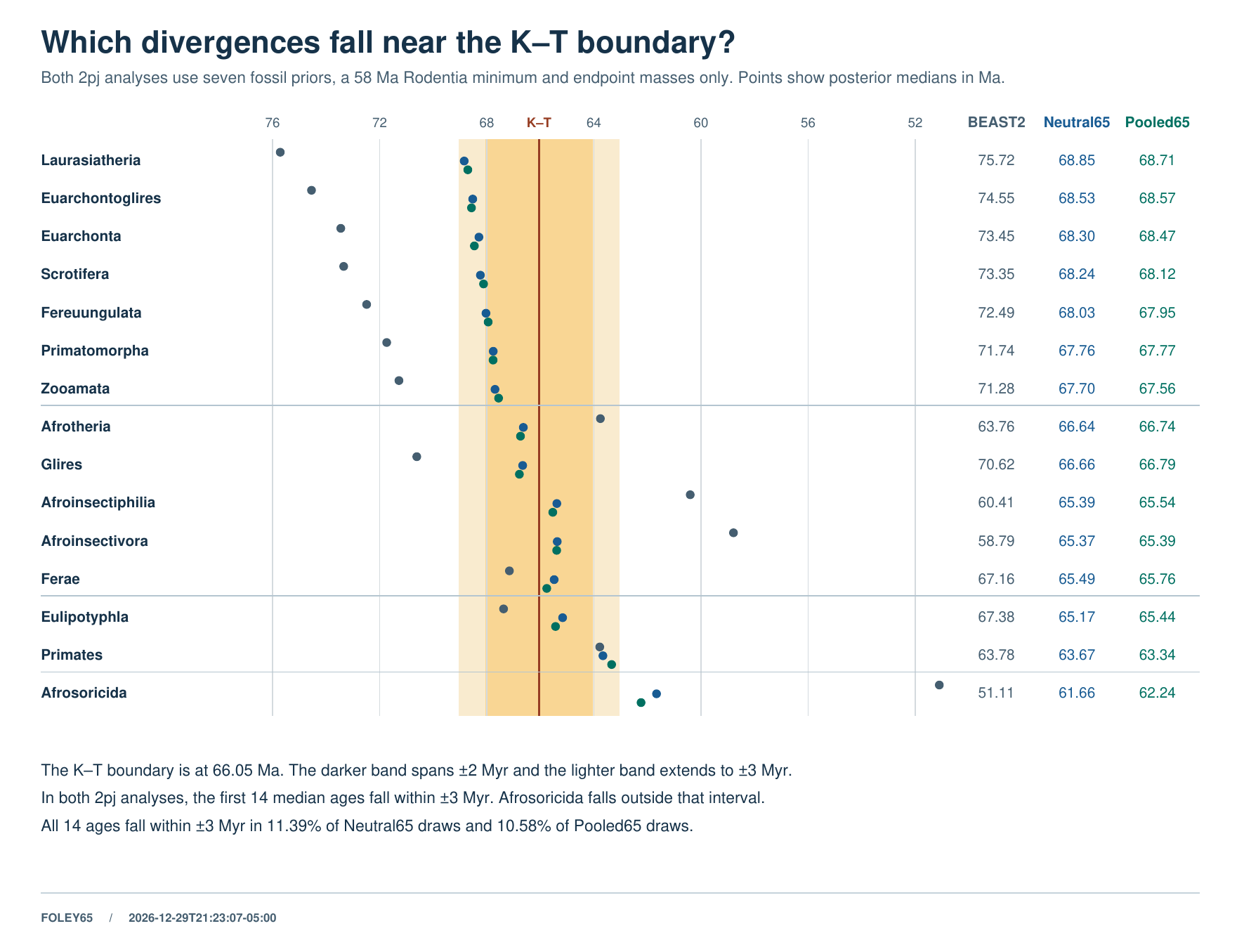}
\caption{Selected divergences relative to the KT boundary at 66.05~Ma. We compare standard Beast2 with the 2pj analyses of Neutral65 and Pooled65 on the same topology, using seven fossil priors and a Rodentia minimum of 58~Ma for both 2pj analyses. The bands extend 2 and 3~Myr on either side of the boundary. The joint proportions refer to the first 14 rows, excluding Afrosoricida.}\label{fig:KT}
\end{figure}
\clearpage

\section{Discussion}
\label{sec:discussion}
Taken together, our results suggest that we should seriously consider an age of 75--85 Ma for the root of Placentalia, probably close to 80 Ma as most likely. There then appears to have been a remarkable burst of superordinal divergences of living placental lineages, almost at the KT boundary, possibly including the first divergences within a couple of living orders, with Eulipotyphla and Primates appearing probably the oldest. In both 2pj analyses with seven fossil priors and a Rodentia minimum of 58 Ma, the median crown ages of Laurasiatheria, Supraprimates and Afrotheria (and indeed of up to 15 superordinal and ordinal splits) fall within the last 3 Myr of the Cretaceous and the first 3 million years of the Tertiary. 

What might these lineages have looked like at the KT boundary? Imagine a huge bolide striking the Earth today, wiping out nearly all mammals weighing more than 200 g and many smaller ones as well. Among the survivors in Eurasia might be a geographically diverse population of mice (Mus) and, in Africa, perhaps a different small rodent. Had Laurasiatheria begun to diversify only shortly before the impact, the differences amongst its surviving lineages might have seemed as slight to an observer as those amongst members of the Mus mouse complex, from Mus domesticus in western Europe to its relatives across Eurasia \cite{geraldes2008}. With nearly all competition gone, mighty mice such as the mice of Gough Island could emerge within a thousand years and continue to diversify to found new orders of mammals.

Much work remains to be done. Larger genomic data sets that include a tarsier would allow us to reconsider deep fossil calibrations such as the divergence of tarsiers from anthropoids used by Waddell et al. \cite{waddell2001}. A few additional genomes may tell us more about the deepest branches of the placental tree. Ancient DNA genomes of lineages such as the extinct West Indian island shrews (Nesophontes) and the extinct native South American ungulates, such as Macrauchenia or Toxodon, would also be welcome additions. But molecular data is coming to an end and extrapolating to the deepest placental divergences reliably will require much more attention to the methodology being used. One important aim is to develop more quantitative fossil calibrations~\cite{carlisle2023}. In particular, how likely is it that a lineage, had it been present, would have escaped detection in the fossil deposits sampled so far?

Recent discoveries, particularly amongst dinosaurs, highlight how dynamic intercontinental dispersal appears to have been late in the Cretaceous~\cite{demic2010,longrich2024,sallam2018}. The early Palaeocene mammal fossil record also suggests some surprising intercontinental movements. Proposed examples include dispersal from North to South America by stem perissodactyls~\cite{welker2015,puschel2024} and also by pantodonts~\cite{marshall1997,muizon2015}. Quantitative integration of such dispersal data with phylogenetic information in a single analysis might well be another long-term aim.

\section*{Acknowledgements}
This work was partly supported by former NIH grant 5R01LM008626 to P.\ J.\ Waddell. The authors thank Hans Thewissen, Mary Dawson, Kevin Mulcahy, and Chris Beard for helpful discussions on fossil data.

\clearpage
% ===== BEGIN former source: data/model_adequacy_results.tex =====
\newcommand{\AdeqReps}{4,999}
\newcommand{\AdeqResult}{At Holm-adjusted \(p<0.05\), the full-table diagnostic flagged all 127 edges and the off-diagonal diagnostic flagged 77 of 127 (29 of 62 internal and 48 of 65 terminal edges). All 127 full tables had excess AA and deficient GG diagonal counts. This shared discrepancy is not evidence of 127 independent process shifts. With no null exceedances for the full tables, 0.0254 is a Monte Carlo resolution limit on their adjusted values.}
% ===== END former source: data/model_adequacy_results.tex =====
% ===== BEGIN former source: supplement.tex =====
\appendix
\setcounter{figure}{0}
\renewcommand*{\theHfigure}{appendix.\arabic{figure}}
\renewcommand{\thefigure}{A\arabic{figure}}
\setcounter{table}{0}
\renewcommand{\thetable}{A\arabic{table}}
\renewcommand*{\theHtable}{appendix.\arabic{table}}
\section*{Appendices}
\newcommand{\resultappendix}[2]{\renewcommand{\thesection}{A#1}\section{#2}}
\resultappendix{3.1}{Checking SNP locations}\label{app:snp}
% 2026-12-29T21:34:19.939213-05:00 PW29k
We located each published SNP column in the first 20 Mb of human chromosome 1 by matching the 65-taxon site pattern exactly, including missing calls. We retained the 6,716 columns whose positions were uniquely determined by the pattern, the published column order and a minimum spacing of 1,000 bp. We used no phyloP scores to resolve positions.

% 2026-12-29T21:34:32.022453-05:00
For each mapped SNP at GRCh38 coordinate $j$, we checked the phyloP score at $j$ and at the two flanking bases (Table~\ref{tab:snp}). The score at $j+1$ fell in the designated class for all 6,716 columns, compared with 785 at $j$ and 1,042 at $j-1$. Thus, writing $i=j+1$ for the position of the qualifying phyloP score, the published site pattern exactly matched the raw alignment at $i-1$, one base earlier in reference coordinates.
\begin{table}[!htbp]
\centering
\caption{Numbers of chromosome 1 SNPs for which the phyloP score at each indicated coordinate fell in the designated class. The published pattern matches the raw alignment at $j$.}\label{tab:snp}
\begin{tabular}{lrrrr}
\toprule Panel & SNPs mapped & $j-1$ & $j$ & $j+1$\\
\midrule
Neutral & 2,196 & 46 & 28 & 2,196\\
Accelerated & 2,196 & 215 & 176 & 2,196\\
Conserved & 2,324 & 781 & 581 & 2,324\\
\midrule
Total & 6,716 & 1,042 & 785 & 6,716\\
\bottomrule
\end{tabular}
\end{table}

\clearpage
\resultappendix{4.2.1}{Rates from further ``archaic'' taxa}
\label{app:proxies}
For each species in Table~\ref{tab:proxies}, we fixed the indicated crown age at 66~Ma and divided the crown-to-tip path length by 66~Myr to obtain the local rate $r$. If $D$ is the path length from the placental root to that crown and $R$ is the rate on this path, the projected root age in Ma is $66+D/R$. The first projection for each species uses $R=r$.

For each tree shrew we also allowed for slower evolution within Euarchonta. An earlier body-mass clock fit to neutral \Ttwo{} estimated the Euarchonta crown rate at $\kappa=0.6721$ times the background rate. We used this ratio as a sensitivity test, holding $r$ fixed and applying $R=r/\kappa$ to the entire path from the root to Euarchonta, including its stem. For \emph{Tupaia tana}, the higher background rate shortens the inferred interval from 17.51 to 11.76~Myr. The two projections for each species thus differ only in the rate applied outside the crown.

\begin{table}[htbp]
\centering\small
\setlength{\tabcolsep}{4pt}
\caption{Single-species projections on neutral \Ttwo{}. Local ($r$) and root-to-crown ($R$) rates are in $10^{-3}$ substitutions per site per Myr. Root ages use unrounded rates.}
\label{tab:proxies}
\begin{tabular}{@{}lllrrr@{}}
\toprule Candidate & Species & Crown at 66 Ma & $r$ & $R$ & Root (Ma) \\
\midrule
Long-tailed tenrec & \emph{Microgale talazaci} & Afroinsectiphilia & 2.799 & 2.799 & 79.35 \\
Chinese tree shrew & \emph{Tupaia chinensis} & Euarchonta & 1.718 & 1.718 & 83.23 \\
Faster outside crown & \emph{Tupaia chinensis} & Euarchonta & 1.718 & 2.557 & 77.58 \\
Large tree shrew & \emph{Tupaia tana} & Euarchonta & 1.691 & 1.691 & 83.51 \\
Faster outside crown & \emph{Tupaia tana} & Euarchonta & 1.691 & 2.517 & 77.76 \\
Common shrew & \emph{Sorex araneus} & Eulipotyphla & 3.046 & 3.046 & 79.33 \\
European hedgehog & \emph{Erinaceus europaeus} & Eulipotyphla & 2.950 & 2.950 & 79.76 \\
Hispaniolan solenodon & \emph{Solenodon paradoxus} & Eulipotyphla & 1.740 & 1.740 & 89.33 \\
Star-nosed mole & \emph{Condylura cristata} & Eulipotyphla & 1.993 & 1.993 & 86.37 \\
\bottomrule
% ===== END former source: tables/proxy_ages.tex =====
\relax% Preserve the original table alignment at the former input boundary.
\end{tabular}
\end{table}

% ===== BEGIN former source: elephant_shrew_matched_appendix.tex =====
\clearpage
\resultappendix{4.3.2}{Body mass informed tip to root regression diagnostics}
\label{app:hiro-regression-diagnostics}
\begin{figure}[!htbp]
\centering
\includegraphics[width=.91\linewidth]{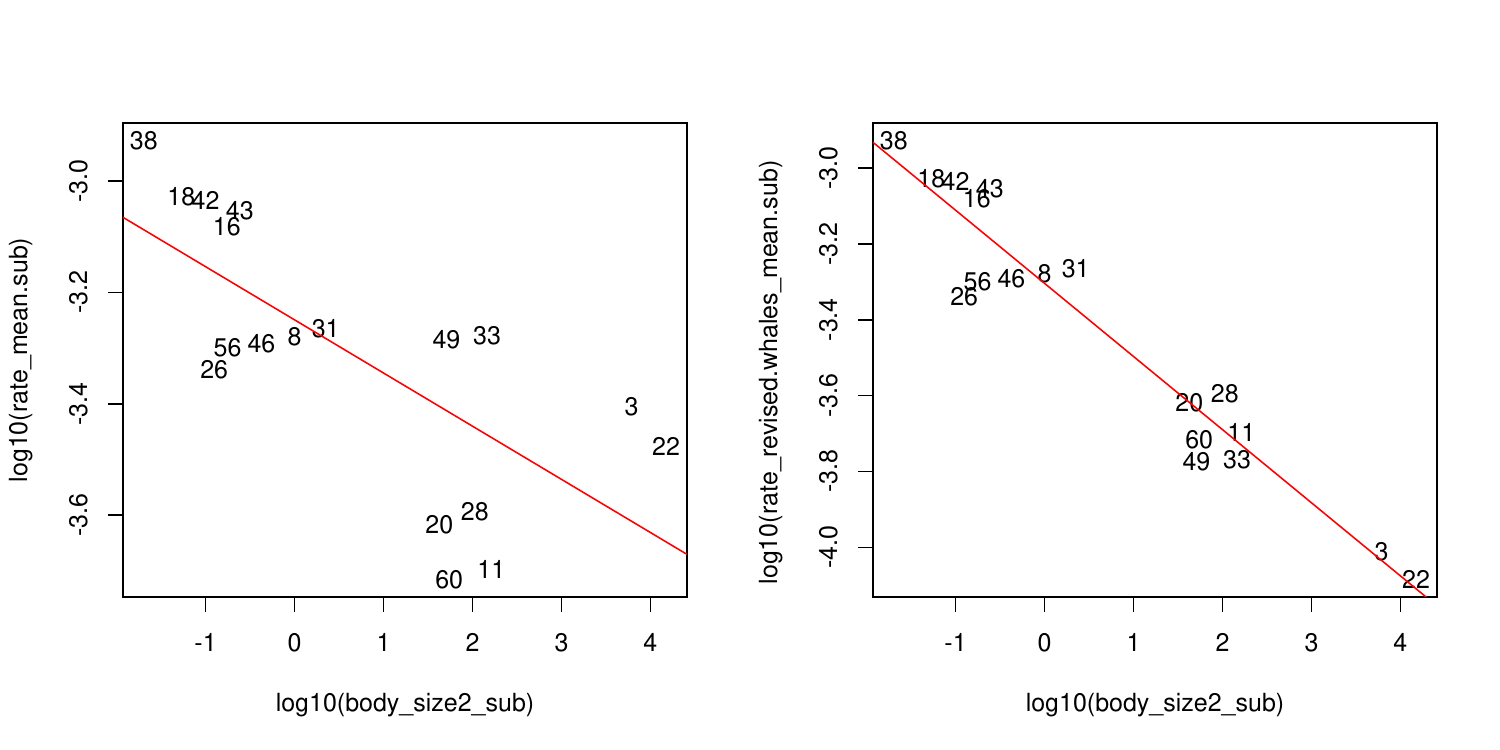}
\caption{\textbf{Terminal-edge regressions} Labels are the 18 training-edge IDs. Horizontal positions are log$_{10}$ geometric endpoint mass in kilograms. Vertical positions are the log$_{10}$ of each terminal rate's arithmetic posterior mean, with original rates at left. The right-hand panel uses the four whale rates recalculated using the crown ages specified in Section 4.3. Red lines fit these plotted means for display. The root projections use separate regressions in each of the 4,362 draws, not the plotted fits.}
\label{fig:hiro-scatter}
\par\medskip
\includegraphics[width=.91\linewidth]{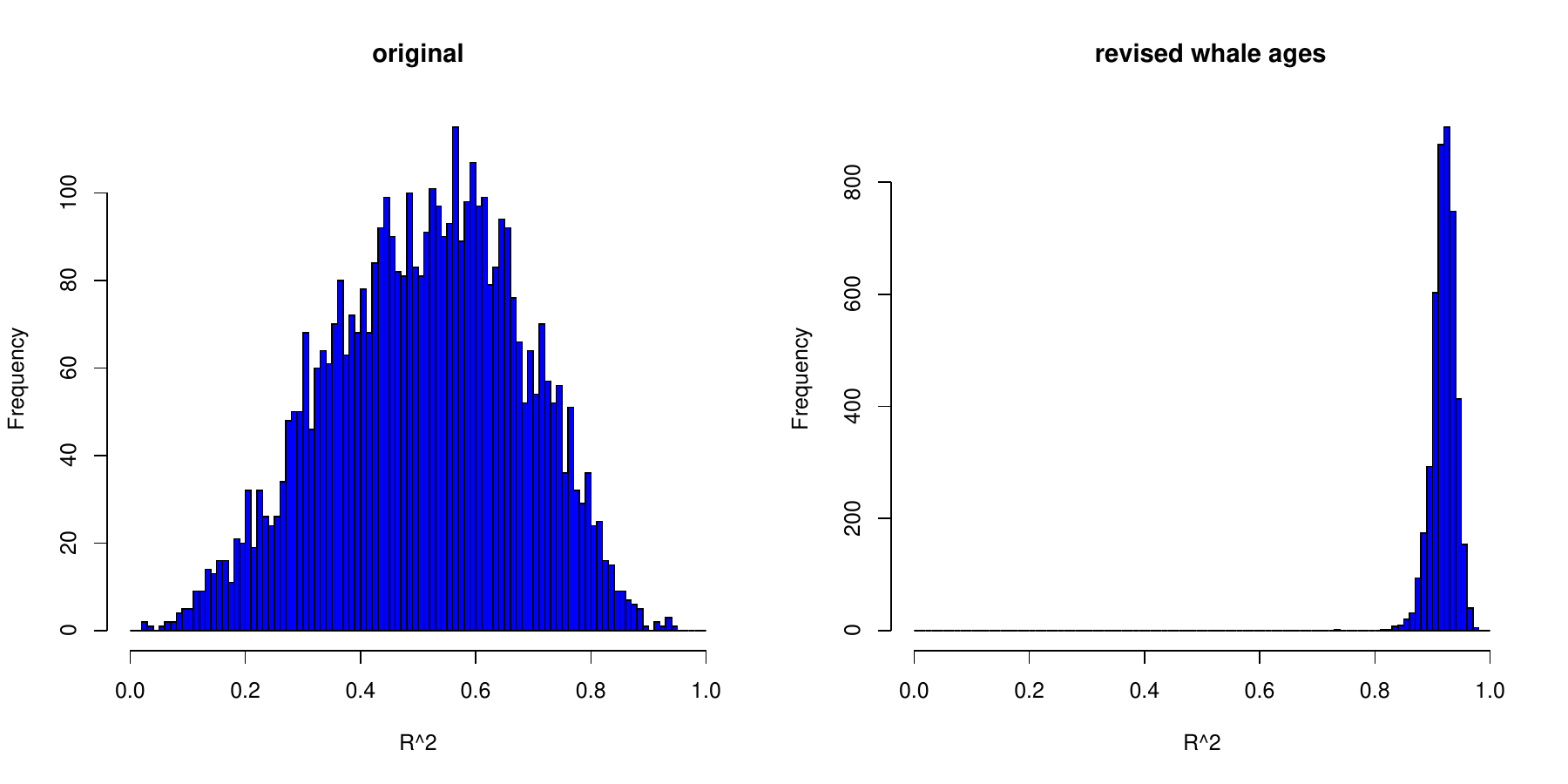}
\caption{\textbf{Distributions of in-sample $R^2$} Both panels use the final body-mass inputs. The left retains the original terminal rates and the right applies the four whale-node age rate refinements. Bin width is 0.01.}
\label{fig:hiro-r2}
\end{figure}

% ===== BEGIN former source: mass_evidence.tex =====
\clearpage
\resultappendix{4.3.3}{Evidence for the body-mass inputs}
\label{app:mass-evidence}
Table~\ref{tab:tip-mass-inputs}. Estimated body masses and AnAge maximum longevity records. A dash indicates an unavailable longevity record. The placental root (node~66) has an assigned mass of 0.05~kg. Node~121 is inferred only in the Beast2 samples. Table~\ref{tab:mass-input-justifications} gives sources, alternative values and fossil comparisons.

\begingroup\small
\setlength{\tabcolsep}{5pt}
\begin{longtable}{@{}rp{.515\linewidth}rr@{}}
\caption{Fixed body masses and maximum longevity records. Tips follow the order of Figure~\ref{fig:beast-ape} from top to bottom. Internal nodes follow in node-index order from 67.}\label{tab:tip-mass-inputs}\\
\toprule Node index & Species or node & Body mass (kg) & Max.\ longevity (yr) \\
\midrule
\endfirsthead
\multicolumn{4}{@{}l}{Table \thetable{} (continued)}\\
\toprule Node index & Species or node & Body mass (kg) & Max.\ longevity (yr) \\
\midrule
\endhead
\bottomrule
\endfoot
62 & \emph{Trichechus manatus} & 322 & 69 \\
34 & \emph{Loxodonta africana} & 4800 & 65 \\
27 & \emph{Heterohyrax brucei} & 2.5 & -- \\
45 & \emph{Orycteropus afer} & 60 & 29.8 \\
19 & \emph{Elephantulus edwardii} & 0.05 & -- \\
36 & \emph{Microgale talazaci} & 0.05 & 5.8 \\
13 & \emph{Chrysochloris asiatica} & 0.043 & -- \\
17 & \emph{Dasypus novemcinctus} & 5.5 & 22.3 \\
59 & \emph{Tamandua tetradactyla} & 4.5 & 19 \\
12 & \emph{Choloepus hoffmanni} & 6.3 & 41 \\
46 & \emph{Oryctolagus cuniculus} & 1.8 & 13 \\
42 & \emph{Ochotona princeps} & 0.1 & 7 \\
43 & \emph{Octodon degus} & 0.235 & 14 \\
31 & \emph{Hystrix cristata} & 20 & 28 \\
56 & \emph{Spermophilus dauricus} & 0.25 & -- \\
26 & \emph{Glis glis} & 0.125 & 8.7 \\
32 & \emph{Jaculus jaculus} & 0.055 & 7.3 \\
38 & \emph{Mus musculus} & 0.0205 & 4 \\
16 & \emph{Cricetomys gambianus} & 1.5 & 8.4 \\
18 & \emph{Dipodomys ordii} & 0.057 & 9.9 \\
8 & \emph{Castor canadensis} & 20 & 23.4 \\
64 & \emph{Tupaia tana} & 0.1978 & 11.6 \\
63 & \emph{Tupaia chinensis} & 0.2 & -- \\
24 & \emph{Galeopterus variegatus} & 1.3 & -- \\
50 & \emph{Propithecus coquereli} & 5 & -- \\
47 & \emph{Otolemur garnettii} & 1.3 & 20 \\
30 & \emph{Homo sapiens} & 62 & 122.5 \\
48 & \emph{Papio anubis} & 18 & -- \\
14 & \emph{Colobus angolensis} & 8.6 & 35.3 \\
10 & \emph{Cebus capucinus} & 2.6 & 54 \\
5 & \emph{Callicebus donacophilus} & 0.8 & -- \\
54 & \emph{Solenodon paradoxus} & 1 & 12.1 \\
55 & \emph{Sorex araneus} & 0.009 & 3.2 \\
21 & \emph{Erinaceus europaeus} & 0.75 & 11.7 \\
15 & \emph{Condylura cristata} & 0.055 & 2.5 \\
52 & \emph{Pteropus vampyrus} & 0.87 & 20.9 \\
53 & \emph{Rhinolophus sinicus} & 0.01 & -- \\
29 & \emph{Hipposideros armiger} & 0.007 & -- \\
58 & \emph{Tadarida brasiliensis} & 0.0125 & 12 \\
40 & \emph{Myotis myotis} & 0.02855 & 37.1 \\
41 & \emph{Noctilio leporinus} & 0.05 & 11.8 \\
51 & \emph{Pteronotus parnellii} & 0.015 & -- \\
2 & \emph{Artibeus jamaicensis} & 0.042 & 19.2 \\
65 & \emph{Vicugna pacos} & 62 & 25.8 \\
6 & \emph{Camelus dromedarius} & 434 & 28.4 \\
57 & \emph{Sus scrofa} & 130 & 27 \\
9 & \emph{Catagonus wagneri} & 34 & -- \\
61 & \emph{Tragulus javanicus} & 2.85 & 14 \\
25 & \emph{Giraffa tippelskirchi} & 800 & -- \\
37 & \emph{Moschus moschiferus} & 10 & -- \\
4 & \emph{Bos taurus} & 750 & 20 \\
28 & \emph{Hippopotamus amphibius} & 3750 & 61.2 \\
49 & \emph{Phocoena phocoena} & 52 & 20.4 \\
33 & \emph{Kogia breviceps} & 425 & 17 \\
22 & \emph{Eubalaena japonica} & 45000 & -- \\
3 & \emph{Balaenoptera bonaerensis} & 7500 & -- \\
20 & \emph{Equus caballus} & 300 & 57 \\
60 & \emph{Tapirus indicus} & 250 & -- \\
11 & \emph{Ceratotherium simum} & 2200 & 45 \\
35 & \emph{Manis pentadactyla} & 2.35 & -- \\
23 & \emph{Felis catus} & 3.9 & 30 \\
7 & \emph{Canis lupus familiaris} & 40 & 27 \\
44 & \emph{Odobenus rosmarus} & 1012 & -- \\
39 & \emph{Mustela putorius} & 0.809 & 11.1 \\
1 & \emph{Ailuropoda melanoleuca} & 117.5 & 36.8 \\
\midrule
\multicolumn{4}{@{}l}{\textit{Internal nodes}}\\
\midrule
67 & Boreotheria & 0.01 & -- \\
68 & Laurasiatheria & 0.01 & -- \\
69 & Scrotifera & 0.01 & -- \\
70 & Fereuungulata & 0.2 & -- \\
71 & Zooamata & 0.2 & -- \\
72 & Ferae & 1 & -- \\
73 & Carnivora & 2 & -- \\
74 & Caniformia & 2 & -- \\
75 & arctoids & 2 & -- \\
76 & Mustela + Odobenus & 2 & -- \\
77 & Perissodactyla & 6 & -- \\
78 & Ceratomorpha (rhino--tapir split) & 12 & -- \\
79 & Cetartiodactyla & 3 & -- \\
80 & Artiofabula & 3 & -- \\
81 & Cetruminantia & 4 & -- \\
82 & Whippomorpha & 3 & -- \\
83 & Cetacea & 300 & -- \\
84 & Mysticeti & 5000 & -- \\
85 & Odontoceti & 50 & -- \\
86 & Ruminantia & 3 & -- \\
87 & Pecora & 20 & -- \\
88 & Moschus + Bos & 20 & -- \\
89 & Suina & 30 & -- \\
90 & Camelidae & 50 & -- \\
91 & Chiroptera & 0.01 & -- \\
92 & Yangochiroptera & 0.01 & -- \\
93 & Noctilio + phyllostomoid bats & 0.01 & -- \\
94 & Artibeus + Pteronotus & 0.02 & -- \\
95 & Myotis + Tadarida & 0.02 & -- \\
96 & Yinpterochiroptera & 0.01 & -- \\
97 & Hipposideros + Rhinolophus & 0.01 & -- \\
98 & Eulipotyphla & 0.01 & -- \\
99 & Mole + hedgehog + shrew & 0.01 & -- \\
100 & Hedgehog + shrew & 0.01 & -- \\
101 & Supraprimates & 0.02 & -- \\
102 & Euarchonta & 0.02 & -- \\
103 & Primatomorpha & 0.02 & -- \\
104 & Primates & 0.02 & -- \\
105 & Anthropoidea & 0.2 & -- \\
106 & platyrrhines & 0.8 & -- \\
107 & Catarrhini & 8 & -- \\
108 & Colobus + Papio & 8 & -- \\
109 & Strepsirrhini & 0.2 & -- \\
110 & Scandentia & 0.2 & -- \\
111 & Glires & 0.02 & -- \\
112 & Rodentia & 0.02 & -- \\
113 & mouse-related rodents & 0.02 & -- \\
114 & Castor + Dipodomys & 0.05 & -- \\
115 & myodont rodents & 0.02 & -- \\
116 & Cricetomys + Mus & 0.02 & -- \\
117 & Sciuromorpha + ctenohystricans & 0.02 & -- \\
118 & Glis + Spermophilus & 0.125 & -- \\
119 & Hystrix + Octodon & 0.25 & -- \\
120 & Lagomorpha (pika--rabbit) & 0.1 & -- \\
121$^{a}$ & Atlantogenata & 0.05 & -- \\
122 & Xenarthra & 0.5 & -- \\
123 & Pilosa & 1 & -- \\
124 & Afrotheria & 0.05 & -- \\
125 & Afroinsectiphilia & 0.05 & -- \\
126 & Afroinsectivora & 0.05 & -- \\
127 & Afrosoricida & 0.05 & -- \\
128 & Paenungulata & 4.5 & -- \\
129 & Heterohyrax + Loxodonta & 4.5 & -- \\
\end{longtable}
\endgroup

\clearpage
\begingroup\footnotesize
\setlength{\tabcolsep}{5pt}
\begin{longtable}{@{}rp{.874\linewidth}@{}}
\caption{Evidence for the masses in Table~\ref{tab:tip-mass-inputs}. Internal masses are assignments by the authors. Fossil estimates give the size of the named specimens or taxa and serve as comparisons for those assignments. Underlined text links to sources.}\label{tab:mass-input-justifications}\\
\toprule Node & Sources and comparisons \\
\midrule
\endfirsthead
\multicolumn{2}{@{}l}{Table \thetable{} (continued)}\\
\toprule Node & Sources and comparisons \\
\midrule
\endhead
\bottomrule
\endfoot
\multicolumn{2}{@{}l}{\textit{Living species}}\\
\midrule
Tips & AnAge~\cite{tacutu2018}. Nodes 4, 7, 16, 17, 18, 19, 20, 21, 23, 26, 31, 32, 34, 35, 36, 37, 40, 41, 42, 43, 45, 46, 47, 54, 55, 57, 61, 62, 65. \\
Tips & Comparisons with AnAge and Amniote~\cite{tacutu2018,myhrvold2015}. Nodes 2, 8, 9, 10, 11, 12, 14, 15, 27, 30, 33, 44, 49, 52. \\
Tips & AnAge~\cite{tacutu2018}; Amniote~\cite{myhrvold2015}. Nodes 6, 38, 39, 58, 59. \\
Tips & Amniote comparison~\cite{myhrvold2015}. Nodes 5, 13, 48, 60. \\
1 & Giant panda mass from AnAge~\cite{anagepanda}. \\
3 & The Antarctic minke species account gives a mass below 10~t~\cite{antarcticminke}. The Amniote entry draws on common minke data~\cite{myhrvold2015,anagecommonminke}. \\
22 & The assigned mass is the lower limit of the reported adult range of 45--60~t~\cite{rightwhalenasm}. \\
24 & The Singapore sample ranged from 0.75 to 1.4~kg and averaged 1.1~kg~\cite{flyinglemurmass}. A wild-caught Sunda flying lemur escaped after 17.5 years in captivity~\cite{lyubetsky2024flyinglemur}. Its age at capture is unknown, so a lifespan of 20 or even 25 years is possible. The separate AnAge record concerns the Philippine species~\cite{anageflyinglemur}. \\
25 & Author's inference. \\
28 & The AnAge mass~\cite{tacutu2018} exceeds the Amniote value of 2,640~kg~\cite{myhrvold2015} and field-guide maxima of 3,200~kg for males and 2,500~kg for females~\cite{haltenorthfield}. \\
29 & The assigned 7~g is likely too low. Reported masses range from 45 to 71.2~g, including 49.99~g in Amniote~\cite{armigerbristol,myhrvold2015}. This species was excluded from regression training. \\
50 & Amniote reports 3.62~kg~\cite{myhrvold2015}. \\
51 & Amniote reports 19.4~g~\cite{myhrvold2015}. \\
53 & Amniote gives 10.255~g~\cite{myhrvold2015}. \\
56 & Amniote gives 200~g~\cite{myhrvold2015}. Body mass may vary seasonally. \\
63 & Adult captive males weighed 130--160~g~\cite{tupaiacaptive}. \\
64 & The 197.8 g input matches AnAge~\cite{tacutu2018}. \\
\pagebreak[4]
\multicolumn{2}{@{}l}{\textit{Internal nodes}}\\
\midrule
66 & The 50~g root assignment represents a small, unspecialized Late Cretaceous eutherian~\cite{wilson2013}. See also the \href{https://pmc.ncbi.nlm.nih.gov/articles/PMC4920311/}{analysis of dietary specialization in early therians by Grossnickle and Newham}. \\
67--69 & The 10~g assignments are near the small end of the Late Cretaceous eutherian size range. Wilson~\cite{wilson2013} estimated about 5~g for \emph{Batodon tenuis}. \\
70--71 & The 200~g assignments use the small Paleocene pantodont \href{https://era.ed.ac.uk/server/api/core/bitstreams/5a6a24ee-fc6a-4307-8dcb-a5935822f005/content}{\underline{\emph{Alcidedorbignya}}} as a size comparison. Its relationship to these nodes is uncertain. \\
72 & For the 1~kg assignment to Ferae, compare the 1.3~kg estimate for one individual of \emph{Miacis petilus}~\cite{heinrich}. \\
73--76 & We assigned 2~kg to each node. Estimates for \emph{Miacis petilus} (1.3~kg for one individual)~\cite{heinrich}, \emph{Hesperocyon gregarius} (2.5~kg)~\cite{lopez} and \emph{Mustelavus priscus} (1.9~kg)~\cite{jacquet} bracket this value. \emph{Lycophocyon hutchisoni} was larger, at about 6~kg~\cite{tomiya}. \\
77 & The 6~kg assignment falls within the 3.9--7.0~kg range for the early equid \emph{Sifrhippus}~\cite{secord2012}. \\
78 & Compare 12~kg with the estimated mean of 9.5~kg for the early tapiromorph \emph{Homogalax}~\cite{rose1996}. \\
79--80 & We assigned 3~kg to both nodes. Estimates for the early artiodactyl \emph{Diacodexis} are 1.37 and 1.62~kg~\cite{dambrosia2017}. \\
81 & The 4~kg assignment lies within the range of estimates for \emph{Indohyus} (node 82). \\
82 & We assigned 3~kg. Estimates for \emph{Indohyus} based on skull and humerus measurements include 1.1, 2.4 and 6.5~kg~\cite{montgomery2013}. \\
83 & We assigned 300~kg to crown Cetacea. A model-based reconstruction gives 166.6~kg~\cite{montgomery2013,waugh2021}. \\
84 & We assigned 5,000~kg to Mysticeti. A reconstruction gives 2,801~kg~\cite{montgomery2013}. \\
85 & Author's inference. For odontocete body-size trends see Montgomery et al.~\cite{montgomery2013}. \\
86 & Compare 3~kg with 4.7~kg for the late Eocene ruminant \href{https://edoc.ub.uni-muenchen.de/26087/1/Guzman_Sandoval_Jonathan.pdf\#page=29}{\underline{\emph{Archaeotragulus krabiensis}}}. \\
87--88 & The 20~kg assignments are comparable in scale to the approximately 30~kg estimated for the Pliocene deer \href{https://www.zobodat.at/pdf/Zitteliana-B_32_0115-0153.pdf\#page=9}{\underline{\emph{Cervus cusanus}}}. \\
89 & Compare 30~kg with dental estimates of 34--53~kg for the fossil suid \href{https://doc.rero.ch/record/210209/files/PAL_E4309.pdf\#page=59}{\underline{\emph{Chleuastochoerus}}}. \\
90 & Compare 50~kg with \href{https://www.scielo.org.mx/scielo.php?script=sci_arttext\&pid=S1405-33222018000200351}{estimates of 25--46~kg for fossil camelids} considered as possible trackmakers in Oaxaca (Table~2). \\
91--97 & The 10 and 20~g assignments lie within the 9--90~g range reported for Eocene stem bats. Estimates include 18.9~g for \href{https://www.cell.com/article/S0960982223012897/pdf}{\underline{\emph{Vielasia sigei}}} and 22.5--28.9~g for \href{https://doi.org/10.1371/journal.pone.0283505}{\underline{\emph{Icaronycteris gunnelli}}}. \\
98--100 & The 10~g assignments use the same size comparison as nodes 67--69~\cite{wilson2013}. \\
101--104 & We assigned 20~g. Early primate comparisons include \emph{Archicebus} and \emph{Teilhardina}, estimated at 39 and 48~g, respectively~\cite{dagosto}. \\
105 & The 200~g assignment is consistent with the small sizes of \href{https://pmc.ncbi.nlm.nih.gov/articles/PMC2841917/}{\underline{Eocene eosimiids}}, which weighed less than a few hundred grams. \\
106 & Compare 800~g with the 583~g estimate for the Miocene platyrrhine \href{https://hdl.handle.net/10197/4943}{\underline{\emph{Chilecebus carrascoensis}}}. \\
107 & Compare 8~kg with estimates of 5--6~kg for \href{https://pmc.ncbi.nlm.nih.gov/articles/PMC2841917/}{\underline{Fayum propliopithecids}}. \\
108 & The 8~kg assignment is about twice the 3.5--4.0~kg estimated for the Miocene monkey \href{https://www.sciencedirect.com/science/article/pii/0047248489900225}{\underline{\emph{Victoriapithecus}}}. \\
109 & Author's inference. The Eocene strepsirrhine \href{https://doi.org/10.1371/journal.pone.0080778}{\underline{\emph{Djebelemur martinezi}}} was smaller (about 70~g) than the 200~g assigned here. \\
110 & The 200~g assignment approximates the masses of the two sampled tree shrews (nodes 63 and 64). \\
111--117 & The \href{https://etd.ohiolink.edu/acprod/odb_etd/ws/send_file/send?accession=osu1275595604\&disposition=inline\#page=58}{molar-based estimate of 14~g for \emph{Microparamys}} provides a comparison for the 20~g assignments. The 50~g assigned to node 114 is the author's inference. \\
118--119 & Author's inference. \\
120 & Author's inference. The 100~g assignment matches the sampled pika (node 42). See also the \href{https://pmc.ncbi.nlm.nih.gov/articles/PMC4377629/}{astragalar comparisons of Fostowicz-Frelik et al.} \\
121$^{a}$ & The 50~g assignment follows the comparison at the placental root~\cite{wilson2013}. \\
122--123 & Author's inference. \\
124--127 & The 50~g assignments follow the small, unspecialized eutherian comparison at the root~\cite{wilson2013}. The sampled golden mole, elephant shrew and tenrec weigh 43--50~g (nodes 13, 19 and 36). \\
128--129 & The 4.5~kg assignments approximate the 5--6~kg estimated for the early proboscidean \emph{Eritherium} assuming a sirenian-like body shape~\cite{gheerbrant2009,larramendi2016}. \\
\end{longtable}
\endgroup

% ===== END former source: mass_evidence.tex =====

\resultappendix{4.4.1}{A single rooted triple tree and folded site patterns}
\label{app:hw-folded-patterns}
Assume one lineage from each of $A,B,C,O$, a Kingman coalescent~\cite{kingman1982} without migration, and the same per-lineage mutation scale $\lambda$ per CU in all contributing populations. Let $c$ be the focal duration separating the $AB$ join from the join with $C$. If the $AB$ pair fails to coalesce in the focal population, which occurs with probability $e^{-c}$, the three ingroup labels are exchangeable after the join with $C$. Each of the three folded splits has expected exposure $1/3$ CU conditional on this failure. To see the magnitude, if the first ingroup pair forms before the outgroup joins, it is uniform among the three ingroup pairs. With that pair formed and one other ingroup lineage, the expected remaining exposure for the induced split is one CU even if the outgroup joins after a finite delay $s$. In fact, its exposure before the join has mean $1-e^{-s}$ and, conditional on survival, its remaining exposure has mean one CU. In the three-lineage state with the pair formed and the outgroup present, the first event occurs after $1/3$ CU on average. With probability $1/3$ it forms the complementary pair, yielding two contributing lineages until the final event at rate one. This adds $2/3$ CU in expectation. If all three ingroup lineages survive to the outgroup join, the first of six equally likely pairings determines the folded split, two pairings per split, and is followed by the same expected one CU. Thus the result using folded site patterns does not require complete coalescence before the outgroup join.

An $AB$ event in the focal population gives expected exposure before the join with $C$ of $\int_0^c(c-u)e^{-u}\,du=c-1+e^{-c}$, including its probability of occurrence. Its contribution after that join is $1-e^{-c}$ by the preceding calculation, so its total excess concordant exposure is $c$. The three edge length estimates share the term $\lambda e^{-c}/3$, and therefore $D=\lambda c$. For $h=\sum_i e_i$ and $a=e_2+e_3>0$, this also gives $c e^c=2h/(3a)-1$. No finite inverse is inferred from an estimated zero length for both alternative edges. Heterogeneous per-CU scales, multiple entering lineages, or a different demographic history remove the stated justification for applying this inversion to fitted edge lengths.

\resultappendix{4.4.2}{Taylor matrix exponential approximations for short internal edge lengths}
\label{app:euler}
This seems to have been an AI driven desire to see what happens when you replace exact matrix exponentiation with an Euler/Taylor expansion approximation. It is not really necessary, but it has only a minor effect upon the accuracy of the method and a small speed up in calculation time. It is also less disturbing than going off and writing poems and planning a wedding. At a fixed generator and total length the transition difference is second order in $\gamma hQ$. We evaluated both transitions at the same 62 neutral local 2p sums of the three edge lengths, the ordinary fitted GTR generator, and its four rate categories, yielding 248 paired matrices. The median sum of the three edge lengths was 0.01420 substitutions/site. Across edges the median worst-category matrix-entry difference was $7.35\times10^{-4}$. The largest entry difference and the largest maximum-row total variation were both 0.02741, at the sampled \emph{Tupaia} split in the fastest category. All 248 approximated transition matrices were stochastic to rounding. This is a comparison at fixed ordinary substitution parameters rather than a matched full likelihood refit. Independently, the archived fixed-flank quartet comparison yielded median absolute errors of 0.556 CU for Euler and 0.554 CU for the central exponential across 36 panel--replicate cases. Reoptimization of other parameters changed the errors substantially more in that benchmark.

\clearpage
\resultappendix{4.4.3}{Worked examples for one internal edge}\label{app:example}
\paragraph{Where is edge 108?}
Find \emph{Colobus} and \emph{Papio} on $T_2$. Trace them back to their first common node. The edge leading into that node is edge 108. Its length in substitutions per site measures the expected number of substitutions at one site. Two substitutions at the same site can restore the original nucleotide, so the length need not equal the fraction of sites with different letters at the two ends.

\paragraph{What do the three lengths mean?}
The four groups around the edge can be paired in three ways. Write $A$ and $B$ for the two sampled descendants, $C$ for the adjacent group and $O$ for the remaining group. The definition in Section~\ref{methods:hw} puts $AC\mid BO$ second. Some numerical files put $AO\mid BC$ second. Exchanging those two labels leaves both the 2p estimate and $|e_2-e_3|$ unchanged. The displayed resolution groups $A$ with $B$. The other two group $A$ with $C$ or $A$ with $O$. A local 2p fit requires the latter two lengths to be equal. A local 3p fit allows them to differ. The rooted triple with its outgroup is $(((A,B),C),O)$. Writing the unrooted split $AB\mid CO$ does not require $C$ and $O$ to be sisters in the rooted tree.

\paragraph{Why does the letter j, for joint, matter?}
A local 2p fit estimates $e_1$ and the common value $e_2=e_3$ at the chosen edge while the surrounding edges use a single transition matrix per edge. In 2pj we reoptimize both quantities at every internal edge jointly with all other free parameters. Thus even with the same equality constraint the estimate at 108 can change. The following lengths are multiplied by 1,000.
\begin{center}
\begin{tabular}{lrrrr}
\toprule
Neutral65 fit & $e_1$ & $e_2$ & $e_3$ & Edge length\\
\midrule
Ordinary ML & --- & --- & --- & 13.60324\\
Local 2p & 13.62937 & 0.43628 & 0.43628 & 13.19309\\
Joint 2p & 13.45242 & 0.41177 & 0.41177 & 13.04065\\
\bottomrule
\end{tabular}
\end{center}
Using the last row, $13.45242-0.41177=13.04065$. Dividing by 1,000 gives $0.01304065$ substitutions per site. The ordinary ML tree has a single fitted length per edge.

\paragraph{What does a zero length $e_{1s}$ mean?}
If the signed difference in equation~\ref{eq:hwlength} is negative, the reported $U$ is zero. Also, three equal positive lengths for $e_1$, $e_2$ and $e_3$ give $U=0$. This differs from a non-coalescent star tree in which all three $e_1$, $e_2$ and $e_3$ must go to zero length. In the companion tree file the nominal value $10^{-8}$ at edge 117 on $T_2(\mathrm{2pj})$ displays a zero species tree estimate.

\paragraph{Coalescent units and substitution units.}
Let $h=e_1+e_2+e_3$ and $q=(e_2+e_3)/h$ for $h>0$. Under the isolated model in Appendix~\ref{app:hw-folded-patterns}, solve $q=2/[3(1+c\exp(c))]$ for $c$. At 108, $h=0.01427597$ and $q=0.05769$, giving $1.78008$ CU. The ancestral substitution scale $h/[c+\exp(-c)]$ is $0.007326$ substitutions per site per CU. Multiplication by $c$ gives the reported $U$ to rounding. The corresponding file fields are \texttt{CoalUnits} and \texttt{e123\_AncSubst}. A calendar rate requires a conversion to years.
\clearpage
\resultappendix{4.4.4}{Nucleotide endpoint matrices and the $F'$ tests.}\label{app:model-adequacy}
\paragraph{Nucleotide endpoint matrices.}
For each of the 127 ordinary \Ttwo{} edges (62 internal and 65 terminal), we sum the 16 joint parent--child nucleotide posterior probabilities across the 38,565 complete variable columns. This gives the reconstructed table \(O\); the reference table \(E\) is the corresponding expectation under the archived GTR+$\Gamma_4$ fit, conditional on the same variable-site rule. We subtract the joint contributions of the four constant tip patterns from the all-pattern expectation and divide by the probability of a variable pattern. This follows the per-edge F' comparison outlined by Waddell et al.~\cite{waddellotapenny2009}. The reconstructed counts are fractional probabilistic estimates.

Let \(O_+=\sum_{a\ne b}O_{ab}\) and \(E_+=\sum_{a\ne b}E_{ab}\). We export the log-likelihood-scale discrepancies
\[
 F'_{15}=\sum_{a,b}O_{ab}\log(O_{ab}/E_{ab}),\qquad
 F'_{11}=\sum_{a\ne b}O_{ab}\log\!\left(\frac{O_{ab}/O_+}{E_{ab}/E_+}\right).
\]
The subscripts are the nominal multinomial degrees of freedom: 16 cells with a fixed total leave 15 degrees of freedom and 12 off-diagonal cells with matched to sum the expected totals leaves 11 degrees of freedom. For directly observed endpoint counts the corresponding likelihood-ratio statistic is $G^2=2F'$. A $\chi^2$ fit statistic gives very similar results most of the time. Here we calibrated the fractional-table discrepancies with \AdeqReps{} iid alignments simulated on fixed T2 under its fitted substitution parameters, each retaining 38,565 variable columns and undergoing the same reconstruction. We denote the adjusted probabilities by $pF'_{15}(\mathrm{Holm})$, $pF'_{11}(\mathrm{Holm})$ and $pF'_{\mathrm{ACGT}}(\mathrm{Holm})$. Their NEXUS fields are \texttt{pHolm15}, \texttt{pHolm11} and \texttt{pHolm\_ACGT}, respectively. The corresponding \texttt{pRaw} fields give the unadjusted simulation probabilities. We adjusted separately for each statistic over 127 edges per tree. The fit was not reoptimized for each simulated alignment. This null distribution does not account for genomic linkage or tree selection. \AdeqResult{}

\paragraph{Why the prime?}
For two sampled sequences we can count the sites with each pair of letters. On an internal edge the endpoint sequences are unknown. A site can contribute a fraction to each of several letter pairs according to the fitted model. Here the prime identifies a comparison based on reconstructed endpoints. The table for edge~108 has parents in rows and children in columns.
\begin{center}
\begin{tabular}{lrrrr}
\toprule
 & A&C&G&T\\
\midrule
A&10945.73&20.17&90.10&15.07\\
C&28.27&9342.85&14.97&100.81\\
G&108.15&20.54&7952.30&19.09\\
T&23.09&77.77&16.26&9789.83\\
\bottomrule
\end{tabular}
\end{center}
The unrounded entries total 38,565. Even when the endpoints match, a site can be variable elsewhere. The off-diagonal totals are 534.29 reconstructed and 559.70 expected. Dividing each set of twelve cells by its own total removes this difference in totals from $F'_{11}$.

For the four child frequencies, let $O_{\cdot b}=\sum_a O_{ab}$ and define $E_{\cdot b}$ likewise. Then
\[
F'_{\mathrm{ACGT}}=\sum_b O_{\cdot b}\log(O_{\cdot b}/E_{\cdot b}).
\]
The first column gives 11,105.25 A's against 10,357.63 expected, an excess of 1.94 percentage points. We use natural logarithms and count a zero observed entry as contributing zero.
\begin{center}
\begin{tabular}{lrrrrr}
\toprule
Edge 108& $F'$ & Exceedances & Raw $p$ & Holm $p$ & RMSE ratio\\
\midrule
$F'_{11}$&8.743&322&0.0646&1.0000&1.53\\
$F'_{15}$&59.308&0&0.0002&0.0254&5.74\\
$F'_{\mathrm{ACGT}}$&52.693&0&0.0002&0.0254&5.95\\
\bottomrule
\end{tabular}
\end{center}
The full table and nucleotide composition show clear departures from expectation on this edge. Restricting the check to the relative frequencies of the twelve types of difference would miss the significant mismatch of observed and expected changes on this edge.
\paragraph{Three colored trees.}
The first tree shows how well the model predicts the relative frequencies of the twelve off-diagonal cells. An edge can have many endpoint differences and still fit this comparison well if the proportions of the twelve types agree. The second tree shows the F' test using all 16 cells. For the third tree, the marginal sums of F' comparisons, we sum down the four parent rows to obtain the child frequencies of A, C, G and T. This marginal check asks whether the model predicts the nucleotide composition at the younger end of the edge. It uses the same log discrepancy as \(F'_{15}\), applied to the four totals.

For each edge let \(o_j\) and \(p_j\) be the reconstructed and model-expected proportions in cell \(j\). For the off-diagonal comparison we divide the two sets of counts by \(O_+\) and \(E_+\), respectively. For the other two comparisons we divide by 38,565. With \(k=12,16\) or \(4\), respectively, the root mean square error in percentage points is
\[
 R=100\sqrt{\frac{1}{k}\sum_{j=1}^k(o_j-p_j)^2}.
\]
We repeat this calculation for each simulated alignment. The colour represents \(R\) divided by the root mean square of the 4,999 simulated values of \(R\) for that edge. A ratio of three means that the discrepancy is three times the model's root mean square discrepancy. The five colour intervals are descriptive. The same intervals apply to all three trees. Within each interval, the colours convey no further ordering.

\paragraph{Why adjusted probabilities recur.}
For \(r\) simulated discrepancies at least as large as the observed log discrepancy, the simulation \(p\)-value is \((r+1)/5000\)~\cite{phipson2010}. Holm adjustment~\cite{holm1979} covers all 127 edges separately for each comparison. The smallest first-step value is \(127/5000=0.0254\). For \(F'_{11}\), 70 edges had no exceedance and five had one each. The next Holm product, \(57(2/5000)=0.0228\), is smaller than 0.0254, so the cumulative maximum gives all 75 edges the same adjusted value. The colour can still distinguish their magnitudes. Simulation precision is limited near the cutoff.

At adjusted \(p<0.05\), the marginal check flagged all 62 internal edges and 63 of the 65 tips. At every internal child node the reconstructed proportion of A exceeded its expectation and that of G fell below its expectation. The median differences were \(+1.61\) and \(-1.23\) percentage points, respectively. The shared excess of AA and deficit of GG warrant checking how the fitted equilibrium frequencies and the selection of sites affect these comparisons. The present calculations do not identify the cause.

\clearpage
\noindent\makebox[\linewidth][c]{\includegraphics[page=1,height=.98\textheight]{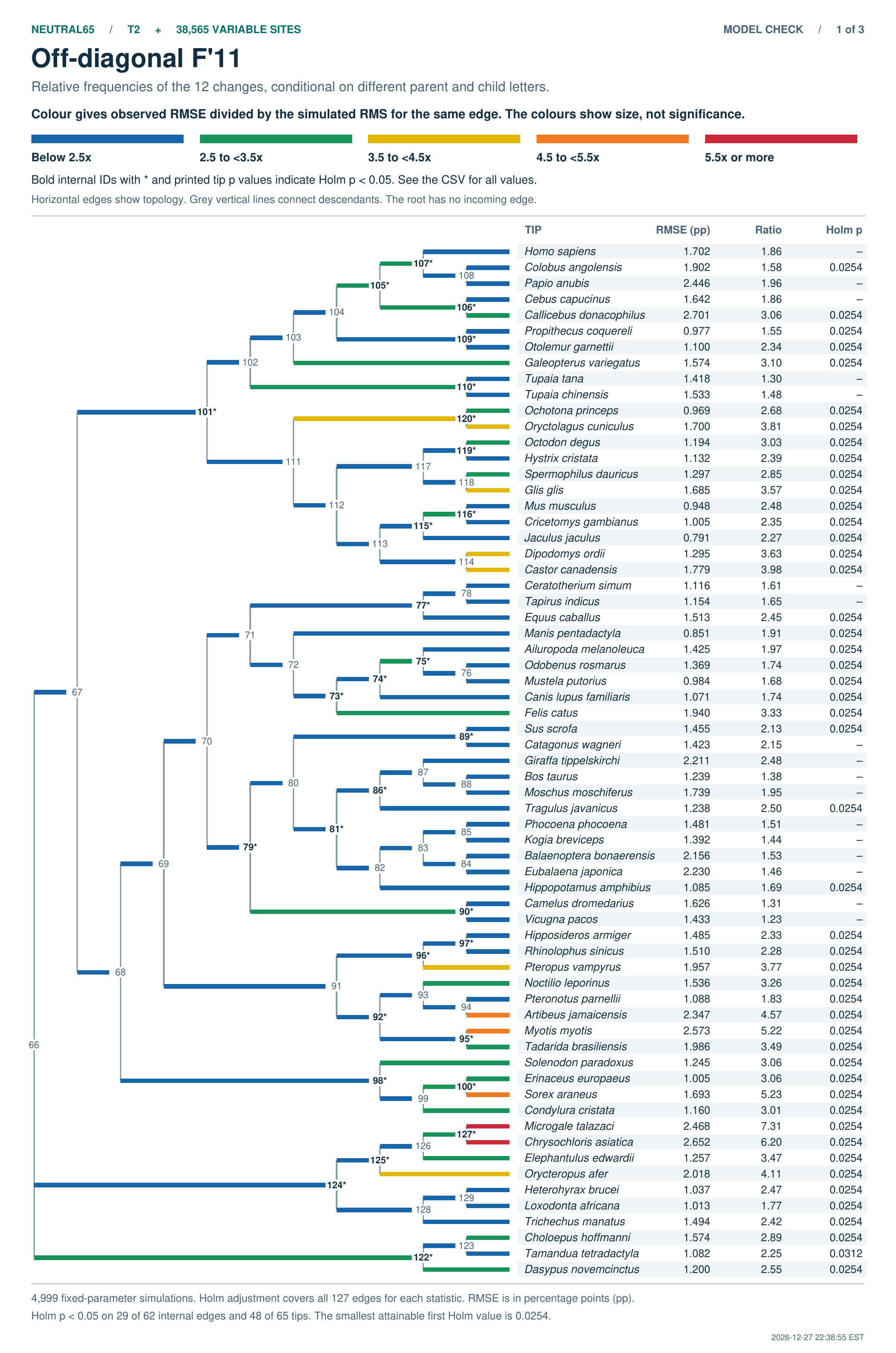}}
\clearpage
\noindent\makebox[\linewidth][c]{\includegraphics[page=2,height=.98\textheight]{figures/T2_Fprime_audit.pdf}}
\clearpage
\noindent\makebox[\linewidth][c]{\includegraphics[page=3,height=.98\textheight]{figures/T2_Fprime_audit.pdf}}
\clearpage

\resultappendix{4.4.5}{Model adequacy and the difference between \texorpdfstring{$e_2$ and $e_3$}{$e_2$ and $e_3$}}\label{app:imbalance}
For each of the 62 internal edges we used the ordinary ML endpoint reconstruction and the absolute difference $\Delta=|e_2-e_3|$ from a local 3p fit on the same Neutral65 alignment. We reestimated the other edge lengths and substitution parameters for each local fit using finite transition matrices. We used the raw log discrepancies because every internal edge passed the Holm significance threshold for the full and child comparisons, leaving no unflagged group for either.

We ranked the edges separately for each quantity, using average ranks for ties. The first column of correlations compares these ranks directly. For the second we regressed each set of ranks on an intercept and the rank of ordinary ML edge length, and correlated the two sets of residuals. The last two columns repeat the comparison with the RMSE ratio in place of the raw discrepancy.
\begin{center}
\begin{tabular}{lrrrr}
\toprule
 & \multicolumn{2}{c}{Raw discrepancy}&\multicolumn{2}{c}{RMSE ratio}\\
Diagnostic & Rank & Partial rank & Rank & Partial rank\\
\midrule
$F'_{11}$&$-0.350$&$-0.116$&$-0.159$&$0.057$\\
$F'_{15}$&$-0.200$&$0.051$&$0.240$&$0.184$\\
$F'_{\mathrm{ACGT}}$&$0.227$&$0.154$&$0.217$&$0.154$\\
\bottomrule
\end{tabular}
\end{center}
For $F'_{11}$, the median $\Delta$ was $0.183\times10^{-3}$ substitutions per site among the 29 internal edges with Holm $p<0.05$ and $0.285\times10^{-3}$ among the other 33. Edge 90 (\emph{Camelus} and \emph{Vicugna}) had the largest internal $F'_{11}$, 74.54, yet $\Delta$ was only $0.077\times10^{-3}$. At edge 126 (Afroinsectivora), $F'_{11}$ was 3.66 and $\Delta$ was $1.517\times10^{-3}$. These are descriptive comparisons of edges sharing sites and evolutionary history. They do not identify the cause of either discrepancy.

\clearpage
\resultappendix{4.4.6}{Symmetry within the reconstructed table}\label{app:symmetry}
The direction of a difference can matter. For example, at edge 108 the reconstructed count for A at the parent and C at the child is 20.17, whereas the reverse count is 28.27. Bowker's statistic compares each of the six pairs of opposite directions. Stuart's statistic compares the four parent totals with the four child totals. In contrast, $F'_{\mathrm{ACGT}}$ compares the child totals with the model's predictions for the child.

Following the decomposition described by Ababneh et al.~\cite{ababneh2006}, write
\[
 B=\sum_{i<j}\frac{(O_{ij}-O_{ji})^2}{O_{ij}+O_{ji}},\qquad
 M=d^\mathsf{T}V^+d,\qquad I=B-M .
\]
Here $d_i$ is row total minus column total for nucleotide $i$. For $i\ne j$, $V_{ij}=-(O_{ij}+O_{ji})$, and the diagonal makes each row sum to zero. The superscript $+$ denotes the Moore--Penrose inverse. A pair with zero total contributes zero to $B$. The internal component $I$ measures the part of the directional discrepancy left after accounting for the margins. The word internal refers to the table, so this calculation also applies to a tip.

For example, suppose A to C, C to G and G to A each have count 12, with count 4 in each reverse direction. All other pairs balance. Each of these three letters sends and receives 16 counts within the cycle. Thus $M=0$, although the three unequal pairs each contribute $(12-4)^2/16=4$ to $B$. The internal component is 12.

We used reconstructed counts and calibrated all three statistics by repeating the reconstruction in each of the same 4,999 fixed-parameter simulations. We calculated upper-tail probabilities including ties and applied Holm adjustment separately across the 127 edges for each statistic. The four margin differences sum to zero, so we removed one redundant coordinate before solving the linear system. The last two columns count edges with adjusted $p<0.05$.
\begin{center}
\begin{tabular}{lrrrrr}
\toprule
 &\multicolumn{3}{c}{Edge 108}&\multicolumn{2}{c}{Edges flagged}\\
Statistic & Value & Raw $p$ & Holm $p$ & Internal / 62 & Tips / 65\\
\midrule
Bowker & 8.7549 & 0.1372 & 1.0000 & 32 & 48\\
Stuart & 6.2114 & 0.0778 & 1.0000 & 12 & 27\\
Internal symmetry & 2.5435 & 0.4238 & 1.0000 & 23 & 40\\
\bottomrule
\end{tabular}
\end{center}
On the following tree colour shows $\sqrt{I/\overline{I}_{\rm sim}}$ for each edge. A ratio of two means that the statistic is four times its simulated mean. This scale differs from the frequency RMSE ratios on the earlier trees.

Under stationary GTR the unconditional expected matrix of joint nucleotide frequencies is symmetric, although conditioning on variable sites may introduce a slight asymmetry. Transposing both the reconstructed and expected matrices leaves $F'_{15}$ and $F'_{11}$ unchanged. We nevertheless adopt the parent-to-child convention throughout, since under non-reversible or non-stationary models the direction of evolution can affect the likelihood calculation~\cite{huelsenbeck2002}, and the choice of endpoint matters for the marginal test.
\clearpage
\noindent\makebox[\linewidth][c]{\includegraphics[page=1,height=.98\textheight]{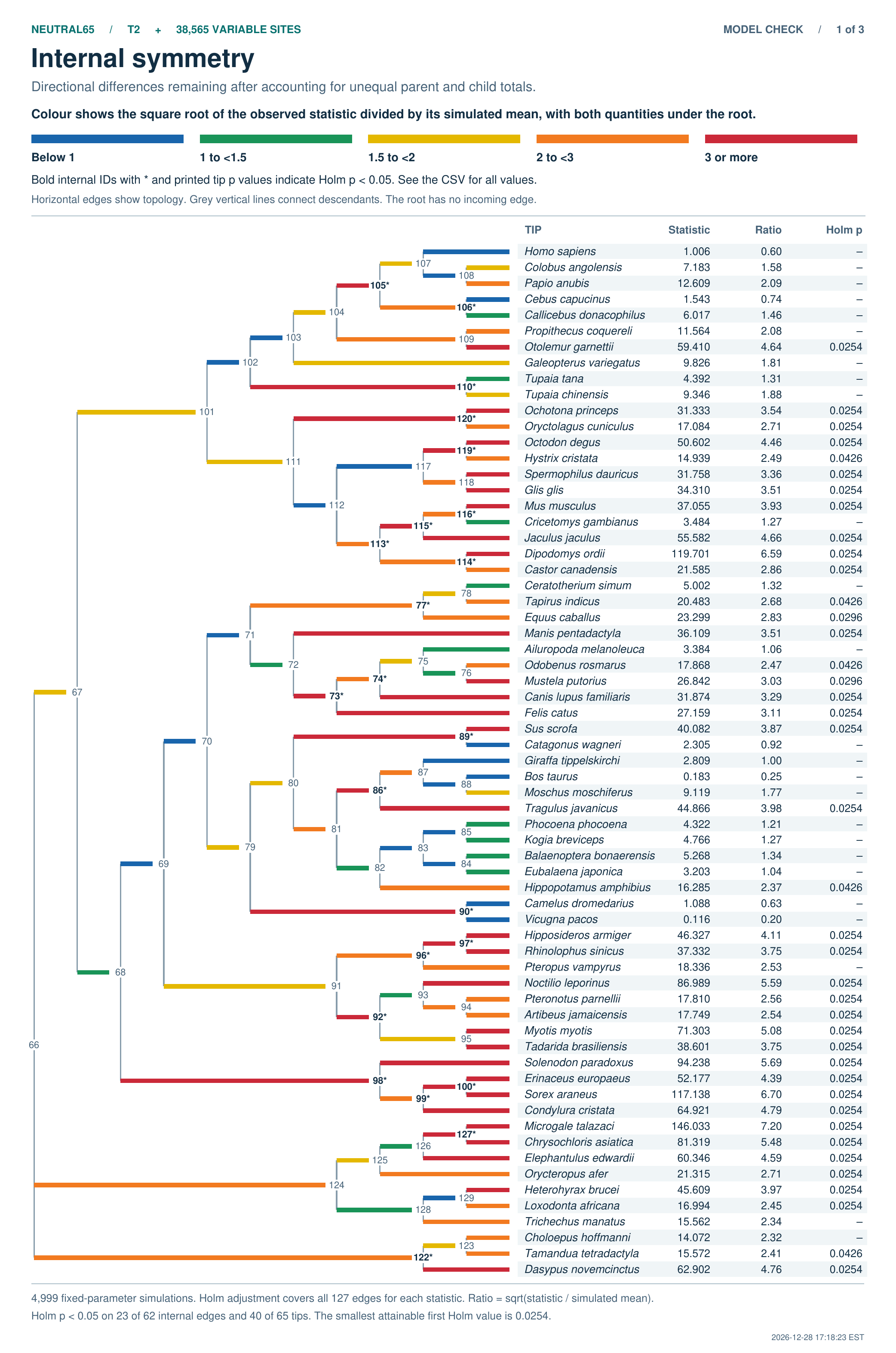}}
\clearpage
\resultappendix{4.4.7}{Inferred ancestral linkage and effective numbers of sites supporting internal edge length estimates}\label{app:siteess}
For each internal edge $j$, let $X_{ij}=1$ if site $i$ supports $e_1$ with probability at least 0.5 under the local Euler 2p fit, and let $X_{ij}=0$ otherwise. We used the Neutral65 fit for the 38,565 neutral sites and the Pooled65 fit for the 44,592 conserved sites. In each case we retained the original order of the selected sites. A lag of $k$ therefore means a separation of $k$ positions in the alignment, not $k$ nucleotides in the genome.

For $N$ sites, the frequency of support for edge $j$ is $\bar X_j=N^{-1}\sum_{i=1}^{N}X_{ij}$. To measure how support at one position covaries with support for the same edge $k$ positions later, we calculated
\[
 \widehat\gamma_j(k)=\frac{1}{N}\sum_{i=1}^{N-k}
 (X_{ij}-\bar X_j)(X_{i+k,j}-\bar X_j).
\]
For a set $J$ of edges and maximum lag $L$, we estimated the variance inflation factor $D_L$ and the effective number of sites $N_{\rm eff}$ as
\[
 D_L=1+2\sum_{k=1}^{L}\left(1-\frac{k}{L+1}\right)
 \frac{\sum_{j\in J}\widehat\gamma_j(k)}
      {\sum_{j\in J}\widehat\gamma_j(0)},\qquad
 N_{\rm eff}=\frac{N}{D_L}.
\]
The Bartlett weights decrease with lag. The factor of two accounts for pairs in both directions. We summed the variances of the individual edge frequencies, first for all 62 internal edges and then for the 26 divergences listed in Appendix~\ref{app:bayesmass}. This gives greater weight to edges with more variable support. It estimates the precision of these frequencies. It need not give the effective sample size for any particular edge length or divergence time.

\paragraph{A check using nonoverlapping blocks.}
We divided each alignment into consecutive blocks of $B=50$ sites, omitting the final incomplete block. For each edge we counted the supporting sites in each block. Under independence the variance of this count would be $B$ times the variance of the individual indicators. We therefore divided the sum of the sample variances of the block counts by $B$ times the sum of the sample variances of the indicators over the same sites. The reciprocal estimates the fraction of sites effectively retained (Table~\ref{tab:siteess}).

\begin{table}[!htbp]
\centering\small
\caption{Effective sample size as a percentage of all sites in each comparison.}\label{tab:siteess}
\begin{tabular}{@{}lrrr@{}}
\toprule
Sites & Edges & 50 lags & 50-site blocks\\
\midrule
Neutral65 & 62 & 94.2 & 94.4\\
Conserved sites of Pooled65 & 62 & 91.2 & 91.1\\
Neutral65, KT comparison & 26 & 97.6 & 96.8\\
\bottomrule
\end{tabular}
\end{table}

\clearpage
\paragraph{Using likelihood scores to infer linkage and effective sample size.}
A site's likelihood score measures how rapidly its log likelihood changes as an edge length changes. For each internal edge we replaced $X_{ij}$ in the calculation above by the derivative of the ascertainment-corrected site log likelihood with respect to $e_1$, $e_2$ or $e_3$, holding the other parameters fixed. We evaluated each derivative at the local Euler 2p estimates. Since $e_2=e_3$ in this fit, changing their shared length changes both together. The score for the shared length is therefore the sum of the two individual scores.

We used $L=50$ for Table~\ref{tab:scoreess}. For Pooled65 we centred the scores separately within the accelerated, neutral and conserved sites. We summed the covariance estimates weighted by the number of sites in each group before taking the ratio, excluding pairs spanning different groups. The percentages describe the precision of the summed scores across sites for each set of edges. They do not give the effective sample size of each estimated edge length or divergence time.

\begin{table}[!htbp]
\centering\small
\caption{Effective sample size for likelihood scores as a percentage of the number of sites. Conserved sites were evaluated using the Pooled65 fit. KT denotes the 26 divergences considered in relation to the KT boundary.}\label{tab:scoreess}
\begin{tabular}{@{}lrrrrr@{}}
\toprule
Sites & Edges & $e_1$ & $e_2$ & $e_3$ & Shared $e_2=e_3$\\
\midrule
Neutral65 & 62 & 97.20 & 99.96 & 99.71 & 99.84\\
Conserved & 62 & 95.59 & 99.58 & 97.98 & 98.49\\
Pooled65 & 62 & 97.40 & 99.86 & 98.88 & 99.03\\
\midrule
Neutral65, KT & 26 & 96.36 & 98.69 & 99.24 & 98.34\\
Conserved, KT & 26 & 97.03 & 97.61 & 99.58 & 98.65\\
Pooled65, KT & 26 & 97.94 & 98.55 & 99.67 & 98.57\\
\bottomrule
\end{tabular}
\end{table}
\clearpage
\resultappendix{4.5.1}{AnAge mass--longevity example}
\label{app:anage}
The mass and longevity records for the 65 species are given in Appendix~\ref{app:mass-evidence}. These regressions use AnAge entries with both adult mass and a longevity estimate.

We fitted ordinary least squares regressions to $\log_{10}$ maximum longevity in years against $\log_{10}$ adult mass in grams for 1,023 mammal records showing values for both attributes, after excluding exact duplicates. The fitted lines have a common slope of 0.193197. The intercept for mammals outside Chiroptera and Euarchonta (gray) is 0.466341. The intercept increases by 0.422885 for bats and by 0.331958 for Euarchonta. The preliminary Sunda flying lemur record (1,500 g, at least 20 years) is plotted separately and was excluded from the regression.
\begin{figure}[htbp]
\centering
\includegraphics[width=.98\linewidth,height=.72\textheight,keepaspectratio]{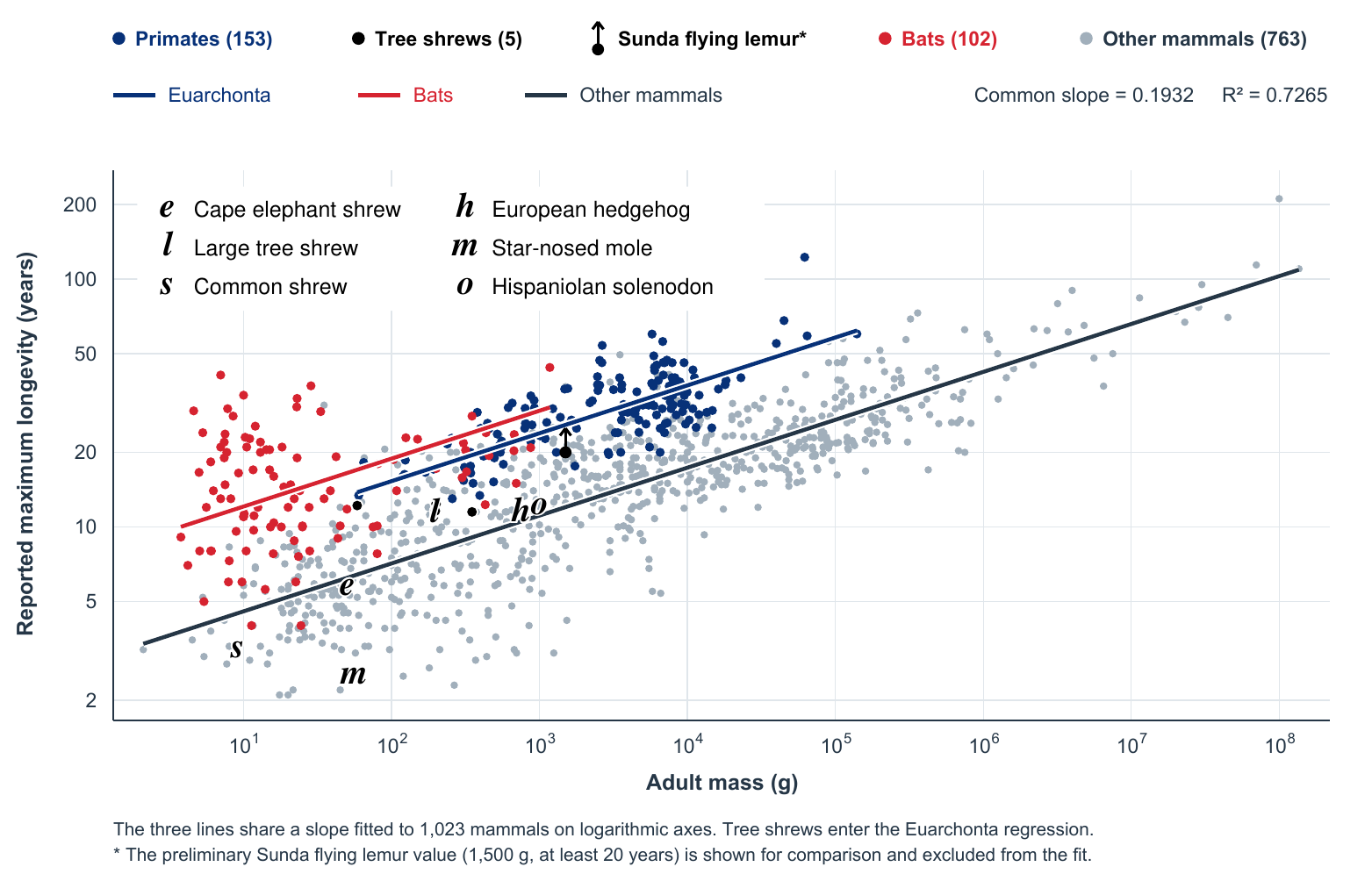}
\caption{Adult mass and reported maximum longevity. The three fitted lines share a slope on logarithmic axes. The black point for the Sunda flying lemur marks 1,500 g and 20 years. The arrowhead illustrates an assumed longevity of 25 years. Black letters mark the “living fossil” comparisons at their observed coordinates. They denote the Cape elephant shrew (\textbf{e}), large tree shrew (\textbf{l}), common shrew (\textbf{s}), European hedgehog (\textbf{h}), star-nosed mole (\textbf{m}) and Hispaniolan solenodon (\textbf{o}). At this scale Talazac's shrew tenrec (\textbf{t}, 50~g, 5.8 years) plots at the same point as \textbf{e} (50~g, 5.7 years) and the letters would overlap. The captive longevity for \textbf{e} was excluded from the fit. The Chinese tree shrew proxy (\emph{T. belangeri}) co-plots at this scale with \textbf{l}, which is centred on the observation for \emph{T. tana} (197.8~g, 11.6 years).}
\label{fig:anage}
\end{figure}

This was effectively the highest BIC regression found when choosing amongst orders and superorders. Adding a negative gradient for the bats had a slightly higher BIC, but it is clear that bats are not heterogeneous in their relationship of body mass to longevity (for example, adding unique parameters for some families and/or genera of bats gave higher BIC scores).
\clearpage
\resultappendix{4.5.2}{Bayesian body mass informed analyses}
\label{app:bayesmass}
\paragraph{What enters the analysis.} For each of the two Neutral65 trees we held its topology and estimated edge lengths in substitutions per site fixed. We used the three-way placental root and excluded edge 117 from the length likelihood in both analyses. The remaining lengths inform the node ages through a model for the rate of substitution. Thus the age intervals are conditional on the input tree and fitted lengths.

\paragraph{From mass to a predicted length.} For an edge lasting $t$ Myr, the basic prediction for the logarithm of its length was $\log(t)+a+bx$. Here $x$ is the natural logarithm of the geometric mean of the two endpoint masses in kilograms, plus the fixed centring constant 0.586667. The errors about the prediction were independent normal variables with a common standard deviation. For example, halving one endpoint mass changes $x$ by half the logarithm of 1/2. Seo, Kishino and Thorne~\cite{seo2004} modelled correlated variation in log synonymous and nonsynonymous rates. Lartillot and Poujol~\cite{poujol} extended this approach to continuous traits including log body mass. Here we use fixed endpoint masses as regression inputs.

\paragraph{Body mass/Rate differences along lineages.} For Euarchonta (node 102) and Chiroptera (node 91) we estimated separate shifts $d$ in the log rate. Each multiplies the predicted rate within that clade by $\exp(d)$ at a given mass. On the incoming stem the shift applies from the midpoint onwards, so the multiplier for the whole stem is $(1+\exp(d))/2$. Longevity does not enter this regression.

\paragraph{Priors and calibrations.} The logarithm of root age in Ma had a normal prior with mean $\log(90)$ and standard deviation 0.4. The other ages were ordered uniformly conditional on root age before applying the fossil densities. Independent normal priors on $a$, $b$ and the two intercept shifts had means $\log(0.002)$, 0, 0 and 0 and standard deviations 1, 0.25, 0.35 and 0.35. The residual standard deviation had a half-normal prior of scale 0.7. Table~\ref{tab:fossil-calibration-priors} gives the five fossil priors and the two additional priors. The final analysis changed only the Rodentia offset from 60 to 58 Ma.

\paragraph{Sampling and summaries.} For each analysis we ran four Hamiltonian Monte Carlo chains~\cite{neal2011}, discarded 4,500 warm-up iterations per chain and retained 8,000 draws per chain. We report posterior medians and central 95\% intervals. We checked rank-normalized split $\widehat R$, including its folded version, and bulk and tail effective sample sizes for all 63 internal ages and five clock parameters~\cite{vehtari2021}.

\paragraph{Counting divergences.} We counted unrounded posterior median ages within 3 Myr of 66.05 Ma. The 15 superordinal divergences were at nodes 67--72, 101--103, 111, 124--126, 128 and 129. The ten ordinal crown divergences were at nodes 73, 77, 79, 91, 98, 104, 112, 120, 122 and 127. We also counted Eueulipotyphla at node 99. These related dates are descriptive comparisons and do not represent independent tests.
\clearpage
\resultappendix{4.5.3}{Sensitivity to fossil calibrations}\label{app:fossilsensitivity}
We omitted each of the seven fossil priors in turn, starting from the analysis with a Rodentia minimum of 58~Ma. Because Ceratomorpha is nested within Perissodactyla, we also omitted both priors together. Endpoint masses and the remaining priors were held fixed.

\begin{table}[!htbp]
\centering\small
\setlength{\tabcolsep}{4pt}
\caption{Sensitivity to fossil calibrations. Root ages are posterior medians in Ma. The oldest counts give the number of the 26 oldest divergences with posterior median ages within 3~Myr of 66.05~Ma. We ranked the unrounded medians separately for each analysis. The fixed counts use the same 26 divergences throughout (Appendix~\ref{app:bayesmass}).}\label{tab:sensitivity}
\begin{tabular}{@{}lrrrrrr@{}}
\toprule
 & \multicolumn{3}{c}{$T_2$} & \multicolumn{3}{c}{$T_2(\mathrm{2pj})$}\\
\cmidrule(lr){2-4}\cmidrule(lr){5-7}
Prior(s) omitted & Root & Oldest & Fixed & Root & Oldest & Fixed\\
\midrule
None & 80.26 & 9 & 9 & 77.53 & 15 & 15\\
Perissodactyla & 80.35 & 9 & 9 & 77.46 & 15 & 15\\
Ceratomorpha & 80.15 & 10 & 10 & 77.43 & 15 & 15\\
Perissodactyla and Ceratomorpha & 79.58 & 11 & 11 & 76.78 & 14 & 14\\
Whippomorpha & 78.67 & 12 & 12 & 76.73 & 14 & 14\\
Chiroptera & 82.14 & 8 & 8 & 79.07 & 9 & 8\\
Rodentia & 83.11 & 8 & 8 & 79.78 & 9 & 8\\
Lagomorpha & 80.41 & 8 & 8 & 77.63 & 15 & 15\\
Stem Proboscidea & 78.51 & 9 & 9 & 75.73 & 11 & 11\\
\bottomrule
\end{tabular}
\end{table}

Omitting Rodentia increased the median root age most, by 2.85~Myr for $T_2$ and 2.25~Myr for $T_2(\mathrm{2pj})$. Omitting either perissodactyl prior alone changed each root estimate by less than 0.11~Myr. Omitting both reduced the estimates by 0.68 and 0.75~Myr, respectively. In the 2pj analyses omitting Chiroptera or Rodentia, the hedgehog--shrew divergence (node~100) fell within the window and contributed to the age-ranked count alone.

% ===== END former source: references.tex =====
\end{document}